\documentclass[journal]{IEEEtran}

\usepackage[T1]{fontenc}
\usepackage[utf8]{inputenc}
\usepackage{amsmath,amssymb}
\usepackage{booktabs}
\usepackage{multirow}
\usepackage{graphicx}
\usepackage{listings}
\usepackage{xcolor}
\usepackage{url}
\usepackage{placeins}
\usepackage{tabularx}
\usepackage{tikz}
\usepackage{makecell}
\usetikzlibrary{arrows.meta,positioning,fit}
\usepackage{pgfplots}
\pgfplotsset{compat=1.18}
\usepgfplotslibrary{groupplots}
\definecolor{vblue}{RGB}{0,114,178}
\definecolor{vorange}{RGB}{230,159,0}
\definecolor{vgreen}{RGB}{0,158,115}
\usepackage[hidelinks]{hyperref}

\newif\ifreviewmode  \reviewmodefalse
\newcommand{\rev}[1]{#1}
\definecolor{changemark}{RGB}{176,92,0}
\definecolor{changeyellow}{RGB}{255,243,120}
\ifreviewmode
  \newcommand{\ch}[1]{{\color{changemark}#1}}
\else
  \newcommand{\ch}[1]{#1}
\fi

\usepackage{caption}
\renewcommand{\thetable}{\arabic{table}}
\renewcommand{\thefigure}{\arabic{figure}}

\newcommand{\ci}[2]{\,[#1--#2]}

\begin{document}

\title{Separating Recall from Precision in Static Application Security\\
Testing: Recall-First Rules and the Limits of LLM-Based Verification}

\author{Sarah~Ali, Jana~El~Feky, Mohamed~Amgad, Osama Ali, Ahmed~Saafan, and~Amr~Elmougy%
\thanks{S. Ali, J. El Feky, M. Amgad, O. Ali and A. Saafan are with Cyber Security Research and Development, Cyshield, Cairo, Egypt (e-mail: sarah.ali@cyshield.com; jana.elfeky@cyshield.com; mohamed.amgad@cyshield.com; osama.ali@cyshield.com;
ahmed.saafan@cyshield.com).}%
\thanks{A. Elmougy is with the Department of Computer Science, School of Sciences and Engineering, The American University in Cairo, New Cairo, Egypt (e-mail: amr.elmougy@aucegypt.edu).}%
\thanks{Corresponding author: S. Ali.}%
\thanks{This work was supported by Cyshield, Cairo, Egypt.}}

\markboth{Preprint, December 2026}{Ali \MakeLowercase{\textit{et al.}}: Separating Recall from Precision in SAST}

\maketitle

\begin{abstract}
\ch{Static Application Security Testing (SAST) rulesets are usually tuned for precision, because developers abandon tools whose output is noisy. The cost is lower recall, and that cost is hard to see, because a vulnerability the rules miss never appears in the report. This study evaluates a different division of labour, in which the ruleset aims for recall and a large language model (LLM) removes false positives in a second stage. The recall-first ruleset comprises 2,070 permissively licensed rules across 15 languages, built from per-language inventories of taint sources, sinks and sanitizers. It is evaluated on production code, on publicly recorded vulnerabilities used during development, and on a pre-registered sample of 252 vulnerabilities drawn after the ruleset was frozen. On that held-out sample, it detects about 1.8 times as many vulnerabilities as the community baseline (75 against 42) at similar site-level precision, and it also leads when a detection must fall silent after the maintainer's fix (31 against 17). About half of the lead remains when a deliberately broad tier of sink-flagging rules is removed. Both rulesets, like pattern-based tools generally, still miss most vulnerabilities, and on production code the recall-first ruleset raises more alerts per confirmed issue. The verifier raises precision, but none of the models tested improves F1 on the publicly recorded vulnerabilities. Recall-first rules built from source and sink inventories therefore keep their detection advantage on new data, while low-cost LLM verification, as evaluated here, trades recall for precision without a net gain.}
\end{abstract}


\section{Introduction}
\IEEEPARstart{S}{tatic} application security testing (SAST) is widely used
to identify security weaknesses during software development. Its practical
value, however, depends on 2 outcomes that are difficult to optimise
simultaneously: detecting vulnerabilities and keeping the resulting findings
useful to developers. An industrial study of 433 labelled alarms from a
commercial code base reports that even the strongest hybrid triage
configuration leaves recall below the 90\% threshold required by the
deploying organisation~\cite{du2026reducing}. A survey of security
practitioners likewise finds that, in this community, False Negatives (FNs) are
regarded as a less acceptable failure than False Positives (FPs)~\cite{ami2024false}.
These findings expose a tension in the design of SAST rules: rules must
identify vulnerabilities that matter to security teams while producing
findings that developers can act on.

\rev{A common response is to tune rules for precision. More restrictive
conditions can make reports quieter and easier to trust, but they can also
exclude variants, aliases, and indirect dataflows that a rule does not
recognise. The resulting loss of recall is difficult to observe from scanner
output: a vulnerability that produces no finding leaves no trace in the
report. Consequently, inspecting reported findings alone cannot reveal which
vulnerabilities the rules failed to detect. When precision and recall are
optimised within a single rule, the rule itself must balance these competing
objectives.}

\rev{This study examines an alternative arrangement that assigns the 2
objectives to separate stages. In the first stage, pattern- and taint-based
rules are designed to identify plausible occurrences of a weakness, accepting
that this broader detection may produce FPs. In the second stage,
a large language model (LLM) examines each finding together with a small source-code window for context and dataflow information, and may discard findings it
judges to be FPs. The intended division of responsibility is
therefore explicit: the rules prioritise detection, while the verifier
attempts to reduce the resulting noise. The detect-then-confirm arrangement
is not itself new; Section~\ref{sec:related} reviews related systems. The
question examined here is whether a recall-first ruleset provides a
measurable detection advantage and whether the verification stage can reduce
FPs without undermining that advantage.}

\rev{Evaluating these questions requires attention to 5 limitations in
existing evidence:}
\begin{enumerate}
\item \rev{\textbf{Benchmark performance may not transfer to production code.}
Verification claims are often evaluated on datasets in which secure examples
are close syntactic counterparts of vulnerable examples. Such tests assess
discrimination within a relatively narrow code context and do not, by
themselves, establish performance on production repositories.}
\item \rev{\textbf{Relative recall is not an estimate of absolute recall.}
Studies that construct ground truth by pooling findings from the tools being
compared cannot include vulnerabilities missed by every tool. Their recall
estimates therefore describe performance against a tool-dependent
denominator, not coverage of all vulnerabilities in the dataset.}
\item \rev{\textbf{Detection is not the same as discrimination.} A rule may flag code because it matches a syntactic pattern associated with a vulnerability, even when the matched code does not exhibit the underlying security weakness. In such cases, the rule detects a resemblance to vulnerable code rather than establishing that the code is actually vulnerable. Comparing the
vulnerable code with the corresponding fixed version helps distinguish
these outcomes.}
\item \rev{\textbf{Verifier clearance does not establish verifier correctness.}
A high rate of dismissed findings does not show that the dismissed findings
were FPs. Evaluation must also consider genuine vulnerabilities
that may be discarded and whether the result depends on the model used.}
\item \rev{\textbf{Development-dataset results do not establish generalisation.}
A dataset consulted during rule development provides evidence about the
rules on that dataset, but cannot independently establish performance on
unseen vulnerabilities. Results on development data must therefore be
distinguished from results on a sample withheld from rule development.}
\end{enumerate}

\rev{The evaluation addresses these limitations through complementary
datasets and measurements. In particular, a sample of 252 vulnerabilities
was drawn after the rules had been frozen and committed, using a protocol
and random seed fixed in advance and excluding every repository represented
in the development dataset. This held-out sample provides this study's
independent test of generalisation. Its results are reported separately
from those obtained on datasets consulted during rule development.}

\subsection{\ch{A Practical Constraint on Ruleset Construction}}
\label{sec:licensing}
\ch{A constraint specific to this research setting meant that the ruleset had to be developed from the ground up rather than adapted from an existing ruleset. This constraint is discussed in detail below because it shaped both the ruleset that could be constructed and the conditions under which it could be released.}

In December 2024, the registry supplying the dominant open ruleset for this engine
class was relicensed under terms forbidding use in a competing product.
\ch{The principal community fork of the engine inherited a Commons-Clause
restriction on its rules}~\cite{commonsclause}. \ch{Both bodies of rules remain
source-available, and both may be read, modified and executed. Neither, however,
satisfies the Open Source Definition's prohibition on discrimination against
fields of endeavour}~\cite{osd}, \ch{and neither may be incorporated into a
commercial or derivative security product.}

\ch{The consequence for an organisation building such a product is not a matter
of preference. Three courses remain available, and each is unsatisfactory. The
first is to license the restricted rules commercially, which reintroduces the
dependency the organisation seeks to remove and is in any case unavailable where
the intended product competes with the licensor. The second is to run the
restricted rules only in the settings the licence permits, which fragments the
product into deployable and non-deployable configurations and makes a customer's
security posture a function of their contract. The third is to author a replacement ruleset under permissive terms, which is expensive and forfeits years
of accumulated community rule-writing.}

\ch{The third course was taken, and its research consequence is the one that
matters here. Because no rule text was copied from the restricted collections,
the authoring process could be instrumented, the provenance of each rule
recorded, and the original rules released under the MIT licence for inspection alongside the 
measurements. Consequently the licensing discontinuity, which is an obstacle from
an engineering standpoint, is the precondition for an evaluation of ruleset
quality that others can reproduce. The resulting ruleset comprises 1,856 original
rules and 214 curated exclusively from permissively licensed upstream sources,
each recorded in a provenance ledger.}

\subsection{Scope of the Recall-First Ruleset}
The recall-first ruleset targets application source code and contains 2,070 rules across 15 programming languages, covering 223 distinct Common Weakness Enumeration (CWE) classes. For application code, it covers the same vulnerability classes as the community baseline, including path traversal, SQL injection, command and code injection, deserialization, cross-site scripting, XML external entity injection, and server-side request forgery. This provides a common basis for the comparison in Section~\ref{sec:eval}.

The ruleset uses taint analysis to detect injection-related vulnerabilities and pattern matching to detect configuration vulnerabilities and API misuse. It does not include rules for infrastructure-as-code or container configuration, and it leaves repository-wide secret scanning to a dedicated scanner, although 48 of its rules flag hard-coded credentials in code. In the deployed platform, these areas are covered by other scanners, including the third-party Checkov scanner for infrastructure-as-code (Section~\ref{sec:pipeline}). For this reason, results are reported both for the recall-first ruleset alone and for the combined scanning stack.

The ruleset's taint tracking is limited to individual files. It therefore cannot follow a data flow from a source in one file to a sink in another.

\subsection{\rev{Objective and Contributions}}
\rev{The objective of this study is to propose a two-stage approach to SAST, consisting of a recall-first ruleset and a language-model-based verification stage. The evaluation examines the detection and verification components separately. It assesses whether the recall-first ruleset achieves higher per-vulnerability recall than the community baseline and whether its findings distinguish vulnerable code from the corresponding fixes. It also investigates the extent to which the verifier reduces FPs while retaining genuine vulnerability findings, and how its behaviour varies across rulesets, language models, and datasets. Finally, the study examines the rule-level failure modes underlying the observed FPs and evaluates whether the existing quality gates are sufficient to expose them.}
\newline

\rev{The 6 research questions (RQs) retain these distinct evaluation objectives.
RQ1 is answered with a same-engine control, so that any advantage can be
attributed to the rules rather than to the analysis engine.
RQ1 and RQ2 address the detection stage; RQ3 and RQ4 examine the precision
cost and behaviour of the verification stage; and RQ5 and RQ6 investigate
the sources of FPs and the ability of the existing quality
gates to expose them.}
\begin{itemize}
\item \textbf{RQ1.} Does a recall-first ruleset achieve higher per-vulnerability
recall than the community baseline on production code and on publicly recorded
vulnerabilities?
\item \textbf{RQ2.} Do the rules distinguish a vulnerability from its fix,
rather than matching the shape of the surrounding code?
\item \textbf{RQ3.} How much precision does the recall-first design cost,
before and after verification?
\item \textbf{RQ4.} Does verifier behaviour generalise across rulesets, models,
and datasets?
\item \textbf{RQ5.} Is the observed FP load caused by recall-first
tuning or by identifiable failure modes in the rules?
\item \textbf{RQ6.} Why did the ruleset's quality checks fail to detect these
failure modes?
\newline 
\end{itemize}

\ch{This study makes 6 contributions.}

\begin{enumerate}
\item \textbf{\ch{A permissively licensed recall-first ruleset.}} \ch{A collection of security rules spanning 15 languages, authored under terms that permit
unrestricted reuse, modification and commercial incorporation.}

\item \textbf{\ch{A documented rule authoring methodology.}} \ch{A reproducible
procedure comprising per-language inventories of taint sources, sinks and
sanitizers, a fixed per-rule workflow, and a licence-enforcing ingestion pipeline
for externally sourced rules.}

\item \textbf{\ch{An evaluation on production code.}} \ch{A comparative study on
11 industrial repositories with vulnerabilities confirmed by human
adjudication, reporting paired significance tests and interval estimates.}

\item \textbf{\ch{An evaluation against maintainers' fixing commits.}} \ch{A
comparative study on publicly recorded vulnerabilities in which the ground truth
is fixed independently of any tool, reporting detection and discrimination as
distinct measures and bounding the result with 4 controls.}

\item \textbf{\ch{A multi-model assessment of language model verification.}}
\ch{An evaluation of the verification stage across 3 datasets and 4 models, with 3 of them run 3 times each on the held-out sample,
identifying the structural condition under which it removes genuine
vulnerabilities.}

\item \ch{\textbf{A taxonomy of rule-level failure modes and their origin.}}
\ch{A classification of the sources of the FP load, together with an
analysis of why the ruleset's own quality gates did not detect them.}
\newline 
\end{enumerate}

\ch{Section~\ref{sec:related} reviews pattern and taint-based analysis, the
FP problem, language model verification and alert triage, and
identifies the gap this study addresses. Section~\ref{sec:design} describes the
ruleset and its authoring methodology, and Section~\ref{sec:pipeline} the
two-stage pipeline in which it is deployed. Section~\ref{sec:eval} reports the
empirical evaluation. Section~\ref{sec:discussion} interprets the findings,
Section~\ref{sec:threats} states the threats to validity, and
Sections~\ref{sec:ethics} and~\ref{sec:openscience} address ethics and open
science, and Section~\ref{sec:future} sets out limitations and future work. Section~\ref{sec:conclusion} concludes the paper by summarising the principal findings of the evaluation. It discusses the recall-first ruleset's detection advantage under the evaluated conditions, the limited evidence that the tested precision-recovery approaches improve overall performance, and the potential to address some FPs through rule-level changes and stronger quality gates. It also draws the central implication that detection, discrimination, and FP reduction should be evaluated as distinct properties, while acknowledging the limits of the evidence.}

\section{Background and Related Work}\label{sec:related}
A growing amount of research has examined rule-based static analysis, the challenges of controlling FPs, and the use of language models to support vulnerability detection and alert verification. This work has explored different approaches to identifying potentially vulnerable code, distinguishing genuine vulnerabilities from benign matches, and reducing the effort required to review static-analysis findings. Together, these studies provide the context for this study and highlight the need to evaluate detection and FP reduction as distinct aspects of a static-analysis pipeline.

\subsection{Pattern and Taint-Based SAST}
Modern lightweight engines~\cite{semgrep}\cite{opengrep} match syntactic patterns
against a normalised abstract syntax tree (AST) and support taint tracking within a single file, without following data across files. A rule
declares sources, sinks, and sanitizers; the engine reports a finding when tainted
data reaches a sink without being sanitised. This approach builds on early static
taint analysis for Java web applications~\cite{livshits2005finding}, the
PHP-oriented tool Pixy~\cite{jovanovic2006pixy}, and scalable interprocedural
formulations~\cite{tripp2009taj}. A common formal basis for interprocedural taint analysis is the interprocedural, finite, distributive, subset (IFDS) dataflow framework~\cite{reps1995precise}. A taint rule's recall depends on the
completeness of its source, sink, and sanitizer inventories, whereas its precision
depends on path sensitivity. Modern engines make taint specifications portable
through a declarative, per-rule grammar, enabling independently authored
rulesets.

The Code Property Graph~\cite{yamaguchi2014modeling} merges the abstract syntax
tree, control-flow graph, and program-dependence graph into a single queryable
structure. Canonical and implemented in Joern and PHPJoern, it underpins much
modern web-vulnerability tooling, though it has been criticised as semantically
shallow and prone to FPs where benign constructs resemble vulnerable
ones~\cite{autovulnphp2026}. The system studied here uses the lighter AST-plus-taint
model, trading interprocedural reach for scan speed and portability across 15
languages. \ch{For this study, this means that recall is governed by the
completeness of the source, sink and sanitizer inventories rather than by engine
sophistication, and that cross-file flows lie outside the measurable envelope of
either ruleset compared here.}

\subsection{The False-Positive Problem}
Previous studies have identified noisy output as an important reason why developers may abandon static-analysis tools. Research on developer experience and tool adoption has found that FP burden can strongly influence whether such tools are accepted and used in practice~\cite{johnson2013why}. Google's
experience report~\cite{sadowski2018lessons} concludes that perceived
False-Positive Rate (FPR) is the strongest predictor of whether a tool is adopted. This
is the pressure that pushes community rulesets toward precision-first tuning.
Charoenwet et al.~\cite{charoenwet2024empirical}, studying real vulnerability-contributing commits, found that both FPs and FNs occur in practice. This indicates that precision-first tuning does not necessarily eliminate FPs. The consequence for this study is that the tuning objective, rather than the engine or the rule language, is the variable worth examining, although the comparison in Section~\ref{sec:eval} varies more than the tuning objective alone (Section~\ref{sec:discussion}). A ruleset designed to prioritize recall must therefore be evaluated on both types of error, rather than on precision alone.

\subsection{LLM-Assisted Verification and Detection}
Recent research has explored several ways of incorporating language models into static application security testing. Some approaches use a model to assess findings that have already been produced by a static analyzer, while others integrate the model into the detection process itself. A further group uses external evidence, such as generated exploits or execution results, to confirm whether a candidate finding represents a real vulnerability. These approaches differ in the role assigned to the language model and in the evidence used to support its decisions.
\subsubsection{Context-Only Verification}
This approach uses an LLM to assess a finding that has already been identified by a static analyzer. The model receives the finding together with relevant code context and is asked to determine whether the reported issue represents a genuine vulnerability or an FP. Li \emph{et al.}~\cite{li2024llift} used an LLM to refine and
prioritise static warnings; LLM4SA~\cite{wen2024llm4sa} supplies a warning with
program-dependence-guided context and asks whether it is an FP,
reporting 81\% precision at 95\% recall across mixed datasets. This study evaluates this post-detection use of an LLM: the ruleset first generates candidate findings, after which the verifier examines each finding and its supplied code context to decide whether it should be retained or suppressed as an FP.
Recent studies suggest that effective verification does not always require the
largest language models. Klieber \emph{et al.}~\cite{klieber2026adjudicate}
report that mid-tier reasoning models, including an open-weight model with 20
billion parameters, achieve at least 98\% recall and at least 94.8\%
specificity when classifying alerts across 3 benchmark suites using
mistake-mitigation techniques.

Similarly, ZeroFalse~\cite{iranmanesh2025zerofalse} finds that, on 1 of its 2
datasets, a model with 21 billion parameters performs better than a model more
than 10 times its size. The study also places efficient models in a group with
low cost, low latency, and consistent $F_1$ scores. However, it notes that
smaller models tend to have lower recall.

In an industrial setting, LLM-based alarm reduction has been reported to cost
between US\$0.0011 and US\$0.12 per alarm~\cite{du2026reducing}. A vendor
benchmark reports that an open-weight model from the same family as one of the
verifiers used in this study detected access-control vulnerabilities
more accurately than a frontier coding agent~\cite{semgrep2026glm}. None of
these studies evaluates the specific models used in this study. However,
the findings support the use of lower-cost models for verification in general,
and the reported loss of recall in smaller models is consistent with the
verifier behaviour observed in Section~\ref{sec:rq4}.

\subsubsection{Language Models Inside Detection}
A second line of work integrates the language model directly into the vulnerability-detection process, rather than using it only to review findings produced by a conventional static analyzer. In these approaches, the model may help identify sources and sinks, recover application-specific functions involved in data flows, or perform parts of the dataflow analysis itself. Artemis~\cite{ji2025artemis}
augments server-side request forgery (SSRF) source and sink inventories in PHP; STaint~\cite{ji2025staint} recovers
custom database read/write functions to reach second-order flows;
LLMDFA~\cite{wang2024llmdfa} has the model perform dataflow analysis directly.
IRIS~\cite{li2025iris} deliberately over-approximates taint specifications and
then applies an LLM contextual-analysis stage; on 120 manually validated real-world Java Common Vulnerabilities and Exposures (CVEs) it detects 55 against CodeQL's 27 at a lower false discovery
rate, and its ablation identifies the contextual stage as necessary for the
precision improvement. IRIS is the closest published analogue to the two-stage approach evaluated in this study: it deliberately broadens taint specifications and then uses an LLM-based contextual-analysis stage to assess the resulting findings. Its results provide evidence for this general design, although its evaluation is limited to 1 language, uses a proprietary engine's specifications, and relies on a frontier model.

\subsubsection{Evidence-Based Confirmation}
A third line of work confirms candidate findings using external evidence
rather than model judgment.
LLMVD.js~\cite{ni2026llmvdjs} proposes candidates, generates proof-of-concept
exploits, and validates them through execution oracles; Artemis prunes infeasible paths
and generates concrete exploits; LLM4PFA~\cite{du2025llm4pfa} reasons over static
path constraints, filtering 72--96\% of FPs while retaining 42 of 45
True Positives (TPs). QASecClaw~\cite{ameen2026qasecclaw} applies multi-agent orchestration,
reporting 88.6\% FP reduction against 3.1\% recall loss, on the Open Worldwide Application Security Project (OWASP) Benchmark only. These report the strongest precision figures in the
literature.

\subsubsection{Limits of Language Model Judgment}
Ullah \emph{et al.}~\cite{ullah2023llms} find LLMs cannot reliably reason about
security vulnerabilities as standalone detectors, and Croft \emph{et
al.}~\cite{croft2023data} show the underlying datasets are substantially
mislabelled. \ch{Replications localise the failure specifically to the judgment
task. Models have been observed declaring escaped input safe, assuming that
non-default configurations were disabled, and concluding that genuinely
reachable sinks were adequately sanitized}~\cite{ni2026llmvdjs}.
\ch{It follows for this study that a verification stage must be evaluated on what it discards as well as on what it
retains, and on more than 1 model, because a self-graded clearance rate cannot
expose this failure.}

\subsection{Alert Triage and Its Pitfalls}
Static-analysis tools can produce more alerts than developers can reasonably investigate, making it important to identify which findings are most likely to represent actionable vulnerabilities. Research on alert triage has therefore examined methods for prioritising findings and distinguishing actionable alerts from those that are less relevant to developers~\cite{muske2021survey}. However, the reported effectiveness of these methods must be interpreted carefully. A relevant finding comes from Kang \emph{et al.}~\cite{kang2022detecting}, who showed that the near-perfect performance reported for some machine-learning alert classifiers was largely attributable to data leakage and duplicated samples. Their findings illustrate how evaluation procedures can overstate the effectiveness of alert-classification methods when information from the evaluation data influences the reported results. \ch{For this study, per-rule precision should be measured rather than used directly to decide which rules to keep or disable. Using the same data to measure precision and select rules may produce a ruleset that is too closely fitted to that data. Therefore, any decision to disable rules based on precision should first be tested on separate, independent data. Section~\ref{sec:threats} discusses this limitation and notes that such testing has not been performed.}

\subsection{\ch{Evaluation Datasets and the Transfer Problem}}
\label{sec:transfer}
\ch{A recurring weakness in this literature is the choice of datasets used to
substantiate detection and verification claims. Synthetic suites pair each
vulnerable case with a secure twin that differs by a single sanitizer or a dead
branch, so a tool is rewarded for discriminating within a narrow syntactic
neighbourhood. Systems report F1 scores above 0.90 on such datasets while the
same approaches degrade sharply on production code, a pattern documented for
learned detectors}~\cite{chakraborty2024revisiting} \ch{and for rule-based
analysis}~\cite{lipp2022empirical}, \ch{and catalogued as a general
methodological pitfall}~\cite{arp2022dos}.

\ch{Datasets assembled from public advisory databases such as the Open Source
Vulnerability schema}~\cite{osv} \ch{and the National Vulnerability
Database}~\cite{nvd} \ch{avoid the adversarial-twin construction, because the
vulnerable and fixed versions are produced by the maintainers rather than by the
dataset author. They introduce a different limitation, namely that only
vulnerabilities whose repair can be localised to a small number of changed lines
can be scored automatically. The lesson for this study is that no single dataset is sufficient, and that a claim measured on a synthetic suite must be
accompanied by the same measurement on code the authors did not construct.}

Unlike precision-first community rulesets, the recall-first ruleset prioritises recall and relies on a separate verification stage to assess the resulting findings. This design differs from approaches that integrate language models directly into vulnerability detection. It also provides broader language coverage than many existing research systems, while retaining the limitations of context-only verification and the lighter-weight analysis used by the underlying ruleset.

\section{System Design}\label{sec:design}

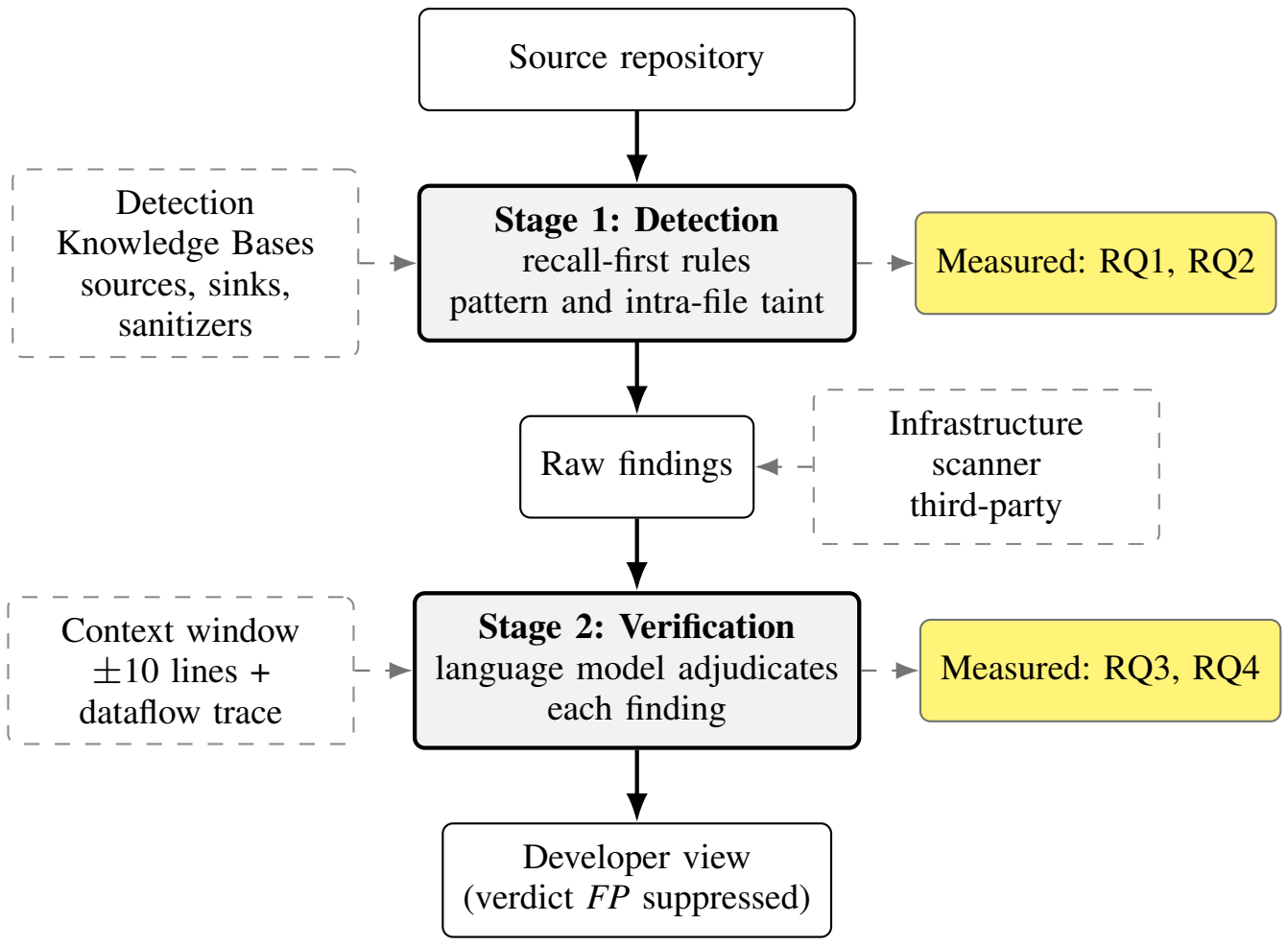
\begin{figure}[h]
\centering
\begin{tikzpicture}[
  font=\scriptsize,
  box/.style={draw,rounded corners=2pt,align=center,inner sep=4pt,minimum height=7mm},
  stage/.style={box,fill=black!5,thick,minimum width=30mm},
  side/.style={box,fill=white,draw=black!45,dashed},
  probe/.style={box,fill=changeyellow,draw=black!55,minimum width=22mm},
  fl/.style={-{Latex[length=2mm]},thick},
  thin fl/.style={-{Latex[length=1.6mm]},draw=black!55,dashed}
]
\node[box,minimum width=30mm] (src)   {Source repository};
\node[stage, below=5mm of src]  (s1)  {\textbf{Stage 1: Detection}\\recall-first rules\\pattern and intra-file taint};
\node[box,  below=5mm of s1]    (raw) {Raw findings};
\node[stage,below=5mm of raw]   (s2)  {\textbf{Stage 2: Verification}\\language model adjudicates\\each finding};
\node[box,  below=5mm of s2]    (dev) {Developer view\\(verdict \emph{FP} suppressed)};

\draw[fl] (src) -- (s1);
\draw[fl] (s1)  -- (raw);
\draw[fl] (raw) -- (s2);
\draw[fl] (s2)  -- (dev);

\node[side, left=4mm of s1, text width=21mm] (dkb)
  {Detection\\Knowledge Bases\\{\scriptsize sources, sinks,\\sanitizers}};
\draw[thin fl] (dkb) -- (s1);

\node[side, left=4mm of s2, text width=21mm] (ctx)
  {Context window\\{\scriptsize $\pm$10 lines +\\dataflow trace}};
\draw[thin fl] (ctx) -- (s2);

\node[side, right=4mm of raw, text width=21mm] (iac)
  {Infrastructure\\scanner\\{\scriptsize third-party}};
\draw[thin fl] (iac) -- (raw);

\node[probe, right=4mm of s1]  (m1) {Measured: RQ1, RQ2};
\node[probe, right=4mm of s2]  (m2) {Measured: RQ3, RQ4};
\draw[thin fl] (s1) -- (m1);
\draw[thin fl] (s2) -- (m2);
\end{tikzpicture}
\caption{\ch{The two-stage detection and verification pipeline.}}
\label{fig:arch}
\end{figure}

\ch{The proposed approach separates vulnerability detection from FP filtering. In the first stage, a recall-first ruleset identifies potentially vulnerable code. In the second stage, a language model examines the resulting findings to determine whether they represent genuine vulnerabilities. This separation allows the detection and verification stages to be evaluated independently. Figure~\ref{fig:arch} illustrates the 2 stages and their respective evaluation measures.}

\subsection{Detection Knowledge Bases}
The effectiveness of taint-based detection depends partly on how completely its sources, sinks, and sanitizers are identified. A Detection Knowledge Base (DKB) is maintained for the 7 languages that account for most of the ruleset: Python, Java, JavaScript, TypeScript, Go, C\#, and PHP. Together, these languages account for 1{,}623 of the 2{,}070 rules (78.4\%) in version 0.4.1 of the ruleset.

The DKB provides a catalogue of taint sources, sinks, and sanitizers for each weakness class. It is available in both machine-readable and human-readable formats and is derived from guidance published by the OWASP, the Common Weakness Enumeration (CWE) dataset~\cite{cwe}, and framework security documentation.

For example, the entry for Structured Query Language (SQL) injection identifies request-derived sources, including request bodies, query parameters, route parameters, headers, and cookies. It also lists query-execution sinks across the relevant drivers and object-relational mappers, including their overloads and aliases, together with sanitizers that legitimately prevent the flow of untrusted input to a sink.

The remaining 8 languages (C, C++, Ruby, Kotlin, Rust, Scala, Swift, and Solidity) do not have a maintained DKB. \ch{These 8 languages hold 447 of the 2{,}070 rules. Of these, 49 are vendored C and C++ rules from an upstream collection and 398 are original rules written without a maintained inventory.} They are evaluated only on small numbers of advisories (for example, 16 Ruby and 16 Rust cases in the held-out sample), so the count of 15 languages describes coverage rather than measured performance. The generalisation argument presented below applies only to languages for which a DKB is maintained. 
The DKBs are built using security guidance and framework documentation as their main references. Their contents are not selected or modified simply to improve benchmark results. However, the process used to compile the DKBs cannot be independently verified. Readers must therefore rely on the documented methodology when assessing how the entries were selected. This limitation is discussed in Section~\ref{sec:threats}.

\subsection{How a Rule Is Authored}
Each individually written rule follows a fixed workflow, which also
defines the basis for its correctness checks:

\begin{enumerate}
\item \textbf{Define the weakness and technology scope:} Specify a combination of CWE, programming language, and framework. Each rule should target one coherent family of sinks and account for the corresponding safe coding pattern.

\item \textbf{Identify relevant elements in the DKB:} Use the DKB to identify the sources, all relevant sink overloads, and the sanitizers for the selected weakness. The completeness of this inventory is a key factor in detection recall.

\item \textbf{Choose the detection mode:} Use taint analysis for injection-related weaknesses. Use pattern matching across the relevant API overloads for configuration weaknesses and API misuse.

\item \textbf{Add a negative guard for the safe form:} Encode the corresponding safe coding pattern as a negative guard. This gives each rule a case in which it should remain silent, helping to prevent FP matches.

\item \textbf{Add standardised metadata:} Include the CWE identifier, OWASP Top 10 category~\cite{owasptop10}, severity, author-assigned confidence, and provenance tag for each rule.

\item \textbf{Create a paired test fixture:} Provide a test fixture in the same programming language as the rule. It must include at least one line that the rule should detect and at least one line that the rule should ignore.

\item \textbf{Run continuous-integration checks:} First, check the rule's structure and metadata using a direct port of the engine's own validator. Then, run the engine's test harness. Merge a rule only if it passes both checks.
\end{enumerate}

All 2{,}070 rules in version 0.4.1 pass their paired test fixtures on the engine version pinned in continuous integration (Semgrep 1.165.0); on Semgrep 1.177.0, 1 Solidity rule fails. This result reflects a requirement of the development process: a rule that fails its corresponding test fixture is not merged into the ruleset. Passing these tests confirms that the rules behave as expected on their test cases, but it does not necessarily demonstrate their quality on real-world code. Section~\ref{sec:gates} examines this distinction.

\subsection{Vendored Rule Ingestion and Licensing}
The 214 non-original rules pass through an eight-stage pipeline designed to bring them into a consistent format and enforce the licensing policy. First, candidate rule--fixture pairs are identified. A licence check then admits only MIT, Apache-2.0, BSD, ISC, and 0BSD licences, while rejecting GPL and Commons-Clause licences. The remaining stages validate the rule structure, assign a stable name, and standardise its metadata. Provenance information is recorded, including the upstream identifier, commit, and licence. Duplicate rules are removed based on their detection-body hash. The fixtures are then rewritten, and the rules are tested again to verify that they still detect the intended cases. Finally, the processed rules are emitted and the integration ledger is updated. A vendored rule is thereafter
indistinguishable in form and quality from an authored one.

\subsection{Scale and Composition}
Version 0.4.1 of the recall-first ruleset, evaluated in Section~\ref{sec:cve}, contains 2{,}070 rules across 15 programming languages. These rules are organised into 247 framework and category packs and cover 223 distinct CWEs. Of the 2{,}070 rules, 1{,}856 are original, while the remaining 214 are vendored from permissively licensed upstream sources.
\ch{The low-noise edition of version 0.4.1 (Section~\ref{sec:heldout}) contains 2{,}065 rules, 1{,}851 original and the same 214 vendored.}

Every rule is a security rule and includes CWE, OWASP, and confidence metadata. Each rule carries 2 author-assigned labels: a \texttt{severity} of ERROR, WARNING or INFO, and a \texttt{confidence} of HIGH, MEDIUM or LOW. By severity, the ruleset comprises 1{,}065 ERROR, 965 WARNING and 40 INFO rules; by confidence, it comprises 712 HIGH, 965 MEDIUM and 393 LOW rules.

The low-confidence tier warrants separate attention because it contributes substantially to both the additional detections and the additional FPs examined in Section~\ref{sec:ablation}. Of the 393 low-confidence rules, 236 are \texttt{-audit} companions. These rules flag potentially dangerous calls without establishing whether attacker-controlled input can reach them. The ablation results show that this group accounts for 23 of the 25 additional CVE detections and 16 of the 18 additional FPs compared with version 0.3.0.

The suite relies primarily on dataflow rather than pattern matching: 1{,}117 rules
(54.0\%) run in taint mode and 953 in search mode. Per-language counts appear in
Table~\ref{tab:langs}. \ch{The versions evaluated in Section~\ref{sec:prod} (0.2.1 and 0.3.0) are smaller and were released before the audit tier and taint propagators were added in version 0.4.0. Section~\ref{sec:threats} specifies which ruleset version was used for each dataset.}

\begin{table}[!h]
\caption{\ch{Number of rules per primary language.}}
\label{tab:langs}
\centering
\begin{tabular}{lr@{\hskip 20pt}lr}
\toprule
Language & Rules & Language & Rules \\
\midrule
Python     & 358 & C         & 98 \\
Java       & 287 & Kotlin    & 55 \\
JavaScript & 280 & Rust      & 52 \\
C\#        & 213 & Scala     & 48 \\
TypeScript & 188 & Swift     & 38 \\
Go         & 169 & Solidity  & 36 \\
PHP        & 128 & C++       & 21 \\
Ruby       &  99 &           &    \\
\bottomrule
\end{tabular}
\end{table}

\section{Pipeline Implementation}\label{sec:pipeline}
\ch{This section describes the verification process and the production environment in which the detection and verification stages operate. It establishes the configuration evaluated in RQ3 and RQ4.}

The recall-first ruleset serves as the Stage 1 detector in a production security platform. During provisioning, the rules tree is bundled into the container image that runs each scan
(the scan worker) and are loaded into each customer organization's configuration when that organization is first set up. The engine automatically detects language-specific directories. A continuous-integration linter, implemented as a direct port of the engine's validator, checks the rules before deployment to ensure that rules passing validation can be loaded by the engine.

The platform supports 5 scanner classes: static application security testing (SAST), software-composition analysis, secret detection, infrastructure-as-code, and container scanning. The recall-first ruleset supplies the SAST class, while Checkov, an Apache-2.0 third-party scanner, supplies the infrastructure-as-code class. The remaining scanner classes are provided by other platform components. Consequently, infrastructure-as-code findings are available in the deployed platform even though the recall-first ruleset does not contain rules for detecting them. The evaluation in Section~\ref{sec:eval} therefore reports results for both the ruleset in isolation and the composed scanning stack.

During a scan, the worker runs the 5 scanner classes against the source repository. Findings from all classes are passed to the same verification layer. For each finding, the verifier receives a fixed payload and consults the verdict store and organisation memory. Only findings classified as \texttt{false\_positive} are removed before the results are presented to developers.

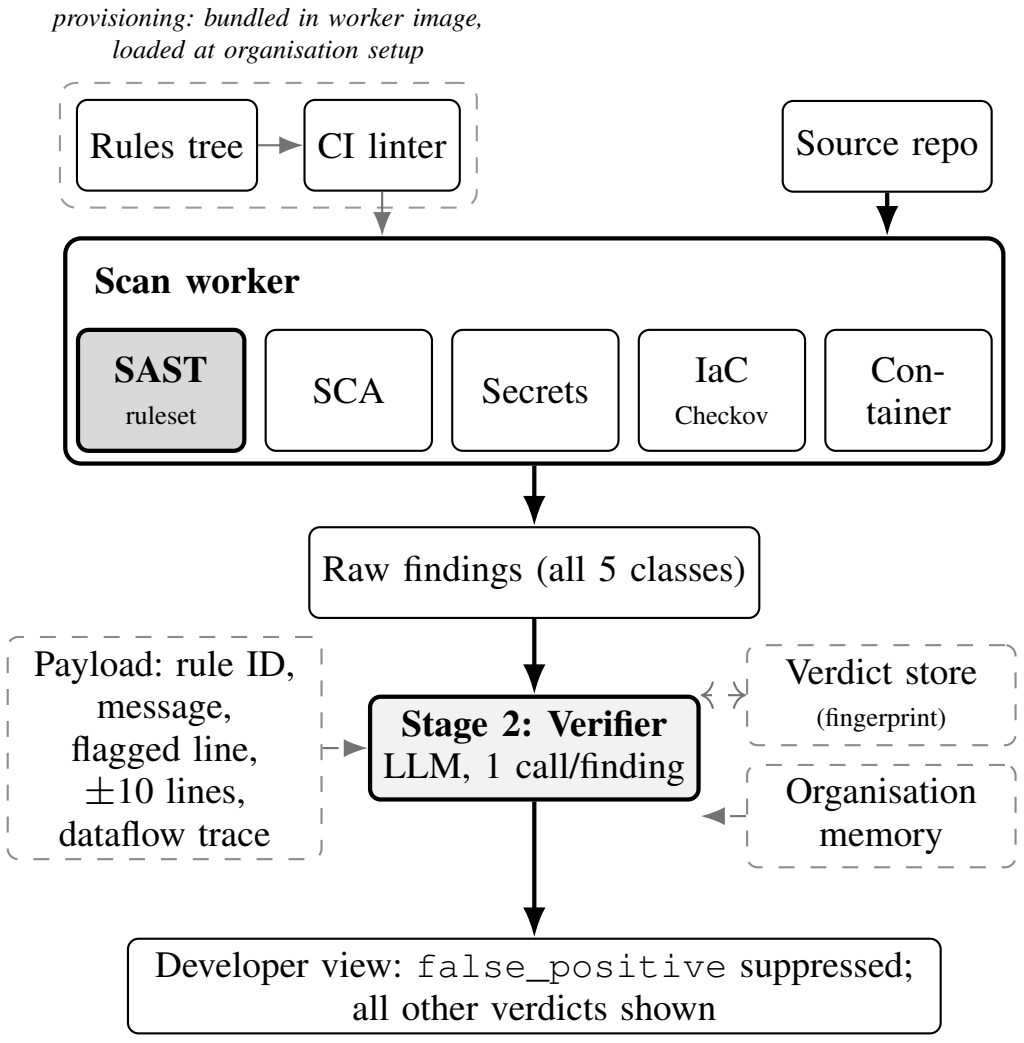
\begin{figure}[!t]
\centering
\begin{tikzpicture}[
  font=\scriptsize,
  box/.style={draw,rounded corners=2pt,align=center,inner sep=2.5pt,minimum height=6mm},
  main/.style={box,fill=black!5,thick},
  small/.style={box,minimum width=11mm,minimum height=8mm,inner sep=1pt},
  sast/.style={small,fill=black!15,thick},
  side/.style={box,fill=white,draw=black!45,dashed},
  grp/.style={draw=black!40,dashed,rounded corners=3pt,inner sep=3pt},
  fl/.style={-{Latex[length=2mm]},thick},
  thin fl/.style={-{Latex[length=1.6mm]},draw=black!55}
]
\node[sast] (c1) {\textbf{SAST}\\{\tiny ruleset}};
\node[small,right=1.2mm of c1] (c2) {SCA};
\node[small,right=1.2mm of c2] (c3) {Secrets};
\node[small,right=1.2mm of c3] (c4) {IaC\\{\tiny Checkov}};
\node[small,right=1.2mm of c4] (c5) {Con-\\tainer};
\node[font=\scriptsize\bfseries,above=1mm of c1.north west,anchor=south west] (wl) {Scan worker};
\node[draw,thick,rounded corners=3pt,inner sep=2pt,fit=(c1)(c5)(wl)] (worker) {};

\node[box,above=9mm of c1.north west,anchor=south west] (rules) {Rules tree};
\node[box,right=3mm of rules] (lint) {CI linter};
\draw[thin fl] (rules) -- (lint);
\node[grp,fit=(rules)(lint),label={[font=\tiny\itshape,align=center]above:provisioning: bundled in worker image,\\loaded at organisation setup}] (prov) {};
\draw[thin fl] (lint.south) -- (lint.south |- worker.north);

\node[box,above=9mm of c5.north east,anchor=south east] (src) {Source repo};
\draw[fl] (src.south) -- (src.south |- worker.north);

\node[box,below=4mm of worker] (raw) {Raw findings (all 5 classes)};
\draw[fl] (worker) -- (raw);
\node[main,below=5mm of raw] (ver) {\textbf{Stage 2: Verifier}\\LLM, 1 call/finding};
\draw[fl] (raw) -- (ver);

\node[side,left=3mm of ver,text width=19mm] (pay) {Payload: rule ID,\\message, flagged line,\\$\pm$10 lines,\\dataflow trace};
\draw[thin fl,dashed] (pay) -- (ver);

\node[side,right=3mm of ver,yshift=3.5mm,text width=16mm] (store) {Verdict store\\{\tiny (fingerprint)}};
\node[side,right=3mm of ver,yshift=-4.5mm,text width=16mm] (mem) {Organisation\\memory};
\draw[thin fl,dashed,<->] (store.west) -- (store.west -| ver.east);
\draw[thin fl,dashed] (mem.west) -- (mem.west -| ver.east);

\node[box,below=9mm of ver,text width=52mm] (dev) {Developer view: \texttt{false\_positive} suppressed;\\all other verdicts shown};
\draw[fl] (ver) -- (dev);
\end{tikzpicture}
\caption{Deployed pipeline. Dashed boxes are verifier inputs.}
\label{fig:deploy}
\end{figure}

Figure~\ref{fig:deploy} illustrates this deployment, from rule provisioning to the presentation of verified findings. The evaluation in Section~\ref{sec:eval}, however, measures the detection and verification stages separately rather than evaluating the complete stateful deployment path.

Each raw finding is sent to the verification layer with its rule identity
and message, the flagged line, and a surrounding source-code window. The verifier
returns \texttt{true\_positive}, \texttt{false\_positive}, \texttt{uncertain}, or
\texttt{unanalysed}; findings verdicted \texttt{false\_positive} are suppressed
from the developer view. The static analyser has already identified a potential vulnerability and located the relevant code. The model therefore does not need to search the repository for vulnerabilities. Instead, it examines the supplied finding and code context to determine whether the reported issue represents a genuine vulnerability or an FP. This makes verification a more limited task than open-ended vulnerability detection, although it still requires one model call for each finding.

Table~\ref{tab:verifier-config} summarises the configuration, where agreement is the share of findings given the same keep-or-discard decision. The verifier models were selected based on their cost and ability to perform the task. For each experiment, this study used the lowest-cost models available that could carry out the required verification. This choice was important because the verifier makes 1 model call for every raw finding, and the number of findings can be high when using a recall-first ruleset. Recent studies also suggest that mid-tier, low-cost models can perform well when assessing security alerts~\cite{klieber2026adjudicate,iranmanesh2025zerofalse}. However, this study does not compare models of different sizes or costs. It therefore cannot determine whether a larger or more expensive model would provide more accurate verification.  Two
parameters constrain all results reported in Section~\ref{sec:rq4}. The context window is a fixed $\pm10$ lines
capped at 2{,}000 characters, and taint tracking is intrafile. For any flow whose
source or sanitizer lies outside that window or outside the file, the verifier's
verdict is uninformed in both directions. Recent work suggests that providing flow-sensitive dataflow traces can improve verifier accuracy more effectively than simply expanding the fixed source-code window~\cite{iranmanesh2025zerofalse}. It also reports that overly broad context can reduce accuracy. This supports the use of targeted dataflow information rather than relying on larger code windows alone.

\begin{table}[!h]
\caption{Verifier configuration as evaluated.}
\label{tab:verifier-config}
\centering
\small
\setlength{\tabcolsep}{4pt}
\begin{tabular}{@{}ll@{}}
\toprule
Parameter & Value \\
\midrule
Models evaluated  & \texttt{glm-5.3-flash} (Z.ai) \\
                  & \texttt{gpt-6-luna} (OpenAI) \\
                  & \texttt{qwen4-35b-a3b} (Alibaba) \\
                  & \texttt{deepseek-v4.1-flash} (DeepSeek) \\
\addlinespace
Temperature       & 0.1 where the API exposes it \\
Context window    & $\pm10$ lines, 2{,}000-char cap, \\
                  & plus the dataflow trace \\
Taint scope       & intrafile \\
Verdicts          & TP / FP / uncertain / unanalysed \\
Suppression       & \texttt{false\_positive} only \\
Cost model        & 1 call per raw finding \\
\addlinespace
Run-to-run agreement & \texttt{glm-5.3-flash} 76--86\% \\
(3 held-out runs)    & \texttt{qwen4-35b-a3b} 93--95\% \\
                     & \texttt{deepseek-v4.1-flash} 93--94\% \\
\addlinespace
Cross-model agreement & 70.2\% (exact verdict 59.4\%) \\
(development dataset) & \\
\bottomrule
\end{tabular}
\end{table}

Verdicts are stored against a stable fingerprint for each finding and reused across scans. An organisation memory also adds previously confirmed verdicts and project conventions to subsequent prompts. The verifier is therefore stateful in deployment and may draw on information accumulated over time. The controlled evaluation does not include this persistent state, a difference considered in Section~\ref{sec:threats}.

\section{Evaluation}\label{sec:eval}

\rev{This section evaluates the 6 research questions using the datasets and
scoring procedures described below. The results are presented in the
manuscript's research-question order. The first group of evaluations
(Sections~\ref{sec:rq1} and~\ref{sec:rq2}) examines comparative
detection and discrimination, including the held-out test of generalisation
(RQ1--RQ2). The next group evaluates the precision cost of recall-first
detection and the behaviour of the verifier across rulesets, models, and
datasets (RQ3--RQ4). The final group analyses the sources of FPs
and the limitations of the existing quality gates (RQ5--RQ6). This sequence
moves from whether the rules detect vulnerabilities, to whether verification
improves the resulting findings, and finally to why some unintended matches
arise. Figure~\ref{fig:heldoutpr} shows the main comparison, each ruleset on the held-out sample alone and with each verifier model.}

\subsection{Experimental Setup}
The evaluation draws on public vulnerable applications, production repositories, and publicly recorded vulnerability advisories. These sources provide different forms of evidence, ranging from documented vulnerable cases to vulnerabilities identified in real projects and their corresponding fixes. The results must therefore be interpreted in light of how each dataset was constructed and whether it was available during rule development. 
The datasets also differ in their coverage of vulnerability classes. The advisory dataset was assembled with preference given to classes covered by the
ruleset. In contrast, the held-out sample was selected without filtering by vulnerability class, and no single class was allowed to account for more than 20\% of the sample. Table~\ref{tab:cveclass} presents the results for
each class on the advisory dataset. Section~\ref{sec:heldout-gitlab} further shows that the choice of vulnerability classes can affect the ranking of the rulesets.

\subsubsection{Benchmark Applications}
Four public vulnerable applications were scored per vulnerability against
their documented catalogues, restricted to sinks observable by pattern- or
taint-based SAST:
OWASP Benchmark 1.2 (Java, 2{,}740 cases with per-line labels, 1{,}415 of them vulnerable)~\cite{owaspbenchmark};
DSVW (Python, 26-entry catalogue collapsed to 14 server-side sinks)~\cite{dsvw};
NodeGoat (JavaScript, 7 SAST-detectable sinks)~\cite{nodegoat}; and DVWA (PHP, 24
must-fire and 8 must-not-fire cases)~\cite{dvwa}. A finding counts as a hit when it reports the expected CWE class at or near the documented vulnerable sink. To allow for small differences in the exact line reported by the scanner, the finding may fall within 4 lines above or below the documented sink. Findings outside this window, or findings that report a different CWE class, do not count as hits. These scores were visible during development and are reported as
engineering evidence only.

\subsubsection{Production Dataset}
The production dataset comprises 11 private repositories. The repositories
contain approximately 90 MB of Go, TypeScript, and Python code, together with
infrastructure and continuous-integration (CI) configuration. The scans produced 1{,}975 flagged sites: 1{,}902 noise sites and
the remainder associated with 44 confirmed issues. Because some issues were
flagged at multiple sites, the confusion matrices below contain 1{,}946 rows. The ruleset was not evaluated against these repositories during its initial development. However, findings from the same repositories were subsequently used to guide the remediation in version 0.3.0 described in Section~\ref{sec:taxonomy}. Consequently, although the initial rules were developed without scanning this dataset, the rules were later modified using evidence from it. The production results should therefore be interpreted as in-sample measurements rather than as an independent evaluation on previously unseen data.

\subsubsection{Advisory Dataset}
The advisory dataset was assembled from public vulnerability
records~\cite{osv,nvd}, and each entry pins a vulnerable commit to the
maintainer's own fixing commit. It comprises 401 entries from 370 distinct
repositories, including Spring, Apache NiFi, Camel, Wicket, Django, aiohttp,
rclone, Symfony, gogs, OpenBao, and Bouncy Castle. The dataset was composed to
approximate the distribution of programming languages found in practice.
JavaScript and TypeScript account for the largest share (28\%), followed by
Python (24\%) and Java (14\%). The remaining entries span C\# (9\%), PHP (8\%),
Go (7\%), C and C++ (4\%), Ruby (3\%), and other languages (3\%: Rust, Scala,
Swift, Kotlin, and Solidity).

The entries span 2017--2026. The dataset was first built with 211 entries, of
which 52\% dated from 2026. It was then expanded to 401 entries to increase
statistical power, with 260 of the 401 entries drawn from 2021--2025,
which lowered the 2026 share to 32\%.

Of the 401 entries, 82 are marked \texttt{sast\_detectable:~false} because the
vulnerability cannot be detected by SAST for a documented reason, such as a
required guard change, an allowlist-completeness fix, or a sink located in
another file. These entries are excluded from every denominator rather than
counted as detection failures. The remaining 319 entries are eligible and form
the denominator for the detection and discrimination measurements on this
dataset.

The inclusion criterion limits what this dataset represents. An entry is
included only when the vulnerable line can be verified as a line changed by
the maintainer's fixing commit.
This favours vulnerabilities fixed by localised changes (such as a Regular Expression Denial of Service (ReDoS)
regular-expression adjustment) over those addressed through broader refactoring
(such as deserialization or Not Only SQL (NoSQL) injection). More than 100 candidates were
excluded because their fixes were too spread out to identify a line reliably.
\textbf{This dataset therefore represents vulnerabilities with clean fixes, not
a uniform sample of vulnerabilities.}

In this study, version 0.4.1 of the recall-first ruleset runs on \texttt{opengrep} 1.25.0 with \texttt{-{}-taint-intrafile} and the baseline on
\texttt{semgrep} 1.177.0, each on its own production engine, with a
same-engine control reported in Section~\ref{sec:controls}. Both engines run with \texttt{-{}-no-strict} and a 30-second timeout per rule.

\subsubsection{\ch{Held-Out Advisory Sample}}
\ch{A fourth dataset of 252 vulnerabilities in 252 distinct repositories across
8 package ecosystems, drawn from 16,406 public advisories after the ruleset
was frozen, under a protocol and random seed committed in advance. By excluding
all repositories from the preceding datasets, this sample constitutes the only
dataset in the study not previously exposed to rule development. Its construction
and evaluation results are presented in Section~\ref{sec:heldout}.}

\subsubsection{Scoring the Advisory Dataset}
A rule receives credit for \textbf{detection} when it reports a finding from the correct vulnerability family within 3 lines of the annotated vulnerable line. A finding belongs to the correct family when its CWE equals the advisory's CWE or appears in a fixed list of equivalent CWEs in the scorer, for example CWE-943 and CWE-564 for SQL injection (CWE-89), and CWE-77 and CWE-88 for command injection (CWE-78). The window is 3 lines on the advisory datasets, 4 on the benchmark applications and 6 on the production dataset, and the results were not tested for sensitivity to it. It receives credit for \textbf{discrimination} when it detects the vulnerability and at least one detecting rule is silent at the same site after the fix. This provides evidence that the rule responds to the vulnerability rather than merely matching the surrounding code pattern, as a rule firing on both versions indicates a match to the underlying code pattern. Since an incomplete scan cannot establish absence, it is recorded as unresolved rather than as a miss, although a qualifying finding within a partial scan still counts as a detection. Detection remains unresolved for 16 of the 319 vulnerabilities on the recall-first ruleset and 4 on the baseline, all of which remain in their respective denominators as not detected. Discrimination is the criterion most synthetic benchmarks cannot test, because it requires a vulnerable and a fixed version of the same code.

\ch{The detection rate measures the proportion of eligible entries for which
a vulnerability is successfully detected, while the discrimination rate
measures the proportion for which detection also distinguishes between the
vulnerable and fixed versions. Formally, let \mbox{$D$} denote the set of
eligible entries, and let \mbox{$T_r \subseteq D$} be the subset for which
ruleset \mbox{$r$} raises a qualifying finding at the annotated site before
the fix. Furthermore, let \mbox{$Q_r \subseteq T_r$} be the subset for which
at least one detecting rule is silent at the same site after the fix.
The detection and discrimination rates are then defined by
(\ref{eq:det}) and (\ref{eq:disc}), respectively.}

\begin{equation}\label{eq:det}
\mathrm{Detection}(r) = \frac{|T_r|}{|D|}
\end{equation}

\begin{equation}\label{eq:disc}
\mathrm{Discrimination}(r) = \frac{|Q_r|}{|D|}
\end{equation}

Results are also reported at the \emph{site level}, where the \emph{site} is
the annotated vulnerable line of each vulnerability. Each site is evaluated
twice: before the fix, as a positive case, and after the fix, as a negative
case. This provides the negative cases needed to compute precision and the
FPR, which the detection and discrimination measures cannot
provide. Sites whose scan was incomplete are excluded rather than counted as
misses. Precision, recall, and the harmonic mean reported in
Table~\ref{tab:cvesite} are therefore calculated using their standard
definitions in Equations~(\ref{eq:pr}) and~(\ref{eq:f1}). The FPR represents the proportion of post-fix sites that are still flagged.

\begin{equation}\label{eq:pr}
P = \frac{TP}{TP+FP}, \qquad R = \frac{TP}{TP+FN}
\end{equation}

\begin{equation}\label{eq:f1}
F_1 = \frac{2PR}{P+R}
\end{equation}

\subsubsection{Scorer Corrections}\label{sec:scorer}
The first results on the advisory dataset were produced by a scorer (scorer v1)
that was later found to be defective and was rebuilt (scorer v2). Scorer v1
cached failed invocations and rule timeouts as clean results, credited deleted
fix-side files as quiet, allowed a same-rule warning \emph{anywhere} in the
fixed file to cancel a detection, counted any same-CWE finding anywhere in the
fixed file as an FP, and scored partial or failed scans as misses.
Scorer v2 records explicit scan states and judges the fixed side at the
annotated site only. All results in Section~\ref{sec:cve} come from scorer v2;
results in Section~\ref{sec:rq4} that still come from scorer v1 are marked where
they appear. Scorer v1 is retained unchanged in the artifact so that every
superseded figure can be reproduced, and Table~\ref{tab:superseded} lists them
with their replacements. The defects ran in both directions, some favouring the
recall-first ruleset and some penalising it, and the rebuild did not change the
ranking, which is weak evidence that the ranking is not an artifact of the
scorer.

An earlier round of 6 measurement defects, found while the advisory dataset was
being built, ran in 1 direction only: each removed entries from the denominator
without recording a miss, and so favoured the recall-first ruleset, while none
inflated the baseline's results. This asymmetry is recorded because it indicates
the direction in which errors of this kind are likely to occur in
vulnerability-detection evaluations.

A further problem with the scorer was found after the first 64 held-out cases
had been evaluated. The scorer applied only the TypeScript rules to TypeScript
files, whereas in production both the JavaScript and TypeScript rules run on
TypeScript files.

This was corrected for all rulesets before the remaining 188 cases were
evaluated, and the first 64 cases were scored again using the corrected version.
Therefore, all held-out results reported in Section~\ref{sec:eval} use the
corrected scorer. The tables of Section~\ref{sec:cve} predate this correction,
which raises detections there from 121 to 123 for the recall-first ruleset and
from 73 to 75 for the baseline; the development figures in
Tables~\ref{tab:transfer} and~\ref{tab:auditgain} include it.

Because the correction was made after the first results had been seen, it is
documented as a deviation from the pre-registered protocol, and the released
protocol records the first 64 cases under both the original and the corrected
scoring. The protocol also defined a repaired configuration, which was fixed
before the remaining 188 cases were evaluated. This configuration differs from
the low-noise edition (Section~\ref{sec:heldout}) by 1 detection on those cases,
so the evaluation reports results for the 2 editions only.
\ch{A second problem with language routing was later found through an automated test. The test checks whether the scorer applies all rules that support each target language. It revealed that the scorer was applying only the rules stored in the folder matching the target file's language. As a result, C rules that also support C++ were not applied to C++ files. Similarly, TypeScript rules that also support JavaScript were not applied to JavaScript files. The same problem also affected several folders in the community baseline.

This problem did not affect production scans, which always run the complete ruleset. The scorer has now been corrected to apply every rule that declares support for the target file's language.

A parity check was then performed by rescanning every evaluated file using the same approach as production. The check found no more than 2 differing cases per ruleset. These differences would change the TP and FP counts by no more than 1 each and would not change the ranking of the rulesets.

The CVE results reported in this study, including those for the verification stage, were produced before this correction and have not been rescored. The parity-check records are included with the released artifact.}

A separate scoring problem affected the production dataset. The scorer matched
each finding using only its first reported line, allowing a difference of up to
6 lines. However, the infrastructure-as-code scanner sometimes reports a finding
as a range covering an entire file, such as lines 1 to 15 of a Dockerfile. As a
result, issues located more than 6 lines from the start of the reported range
were incorrectly counted as missed, and only 7 of the scanner's 17 detections
were counted. A second error had added the detection counts of the 2 tools
without accounting for issues detected by both. All production results in
Section~\ref{sec:prod} use the corrected scoring method, which raises the
combined stack's recall from the previously reported 56.8\% to 79.5\%.

\subsubsection{Ground Truth on the Production Dataset}
Ground truth was established through \emph{LLM-assisted adjudication with
human verification}. The procedure is described precisely because it defines
the evidential limits of every production-dataset result. The CVE dataset uses a different and stronger construct, the maintainer's own fixing commit, and none of what follows applies to it. An LLM with read access to the complete repository (not the pipeline's verifier, and not restricted to its $\pm10$-line window) was given each finding and asked whether it was a real
vulnerability; a security engineer then reviewed the model's determinations
against the source. Both rulesets were run on the same production repositories. The recall-first
ruleset raised 2{,}167 findings in total, of which 1{,}177 were reviewed and
labelled. The baseline raised 768 findings in total, of which 497 were reviewed
and labelled, giving 1{,}674 reviewed findings overall. The remaining findings
were not reviewed individually; their precision was estimated from these
labels, as described below. 

Two properties of this procedure are important. First, the evaluation
model is \emph{not} the system under test. It is a different model, invoked separately, with whole-repository context rather than a fixed window, so it can follow a taint flow across files and observe sanitizers the deployed verifier structurally cannot see. This asymmetry works against the recall-first system, because the evaluation model can rule out
findings the deployed verifier retained, so it does not inflate the reported results. Second, and less favourably, human effort was directed at findings the model
had already assessed rather than at the source independently, so a vulnerability
the model dismissed and the reviewer did not revisit would not enter the ground
truth. This is a construct-validity limitation which is mentioned in
Section~\ref{sec:threats}. Per-rule precision was estimated in 2 ways. For most rules, a random sample of findings was reviewed and labelled. However, if a rule targeted a library that was confirmed to be absent from a repository, all findings from that rule in that repository were counted as FPs, so no sampling was needed. The estimates for individual rules were then weighted by the number of findings
produced by each rule. The precision intervals were calculated using Monte Carlo simulations based on the per-rule posterior distributions. As an independent check, another random sample of 20 findings was reviewed without grouping them by rule. Only 1 was a TP, giving a precision of 5.0\%. This result
falls within the estimated precision range for the recall-first ruleset (4.3--8.7\%; Table~\ref{tab:dedup}).

\subsection{Recall on Benchmark Applications}
The recall-first
ruleset leads recall on all 4 public datasets, as seen in Table~\ref{tab:dev}. An unweighted mean is not reported due to
the substantial difference in dataset sizes, particularly between the
OWASP Benchmark ($n = 1{,}415$) and NodeGoat ($n = 7$), where a single
case reversal on NodeGoat shifts its point estimate by approximately
14 percentage points. The OWASP Benchmark predates both rulesets and community rules are frequently tuned against it, conferring a home-field advantage on the baseline and making this comparison conservative.

\begin{table}[!h]
\caption{Recall on the benchmark applications (engineering evidence only).}
\label{tab:dev}
\centering
\small
\begin{tabular}{lrrr}
\toprule
\makecell[l]{Dataset \\ (language)} & $n$ &\makecell[r]{Recall-first\\ruleset} & Semgrep CE \\
\midrule
\makecell[l]{OWASP Benchmark 1.2 \\ (Java)}
& 1{,}415 & \textbf{93\%} & 88\% \\
NodeGoat (JavaScript)      & 7       & \textbf{86\%} & 43\% \\
DSVW (Python)              & 14      & \textbf{64\%} & 36\% \\
DVWA (PHP)                 & 24      & \textbf{46\%} & 29\% \\
\bottomrule
\end{tabular}
\end{table}

\subsubsection{\ch{Absolute Scores Do Not Transfer Across Dataset Types}}
\ch{The recall scores on the development datasets (Table~\ref{tab:dev}) should
not be read as estimates of field performance, and the size of the gap can be
measured directly. During development, the same snapshot of the ruleset was evaluated on 4 types of dataset using the same scoring process on the same day. It achieved about 95\% recall on the OWASP Benchmark~\cite{owaspbenchmark}, 24\% on a subset of the NIST Juliet suite~\cite{juliet}, and between 57\% and 77\% across the 3 applications with documented vulnerability catalogues. On an earlier version of the advisory dataset, which contained 168 entries, recall was 40\%. However, when the ruleset was also required to remain silent on the corresponding fixed code, recall fell to 11\%.

These results come from a different development snapshot and scoring harness than those used for Table~\ref{tab:dev}. Although the absolute recall values differ, the ranking remains unchanged: the recall-first ruleset achieves the highest recall across all 4 dataset types.

This comparison shows why benchmark results alone may give an overly positive view of real-world performance. Citing the OWASP Benchmark without also reporting results on a dataset of real vulnerabilities overstates field performance by about 2.4 times. When the ruleset must also remain silent on the fixed code, the difference increases to about 9 times. One rule written from the Benchmark's own
list of missed cases recovered 40 of 40 Benchmark cases and found no genuine
vulnerabilities across 5,104 open-source Java files, and was therefore removed.}

Rule-only precision on the OWASP Benchmark is 65\% against the baseline's 69\%,
and on the pure-SAST Youden index, the baseline remains ahead. This
is the expected cost of recall-first tuning at the rule stage, and the reason the
verification stage is load-bearing rather than incidental.

\subsection{RQ1: Recall against the Community Baseline}\label{sec:rq1}
RQ1 is answered on 3 datasets: production code owned by the authors' organisation, publicly recorded CVEs, and a pre-registered held-out sample not used during rule development. A second community baseline then tests whether the result depends on the choice of baseline.

\subsubsection{Production Code}\label{sec:prod}
This part measures recall on code that the authors' organisation owns and can review directly.

Table~\ref{tab:issue} reports issue-level results over the production
dataset for 3 tool stacks, with and without the verifier. \ch{It covers the 44 confirmed issues, counting TPs per confirmed issue and FPs per noise site, and its rows with the verifier are modelled rather than measured (Section~\ref{sec:rq4}). Tables~\ref{tab:issue} and~\ref{tab:surface} keep the first adjudication's 44 issues. A blind re-adjudication (Section~\ref{sec:threats}) overturned 5 of them (1 CSV-injection, 2 security-group and 2 ReDoS issues) and added 1, for 40 in total. None of the 5 had been detected only by the recall-first ruleset, and the tables have not been recomputed on the revised 40.} Recall here is \emph{relative}. This means that the denominator includes only issues that were
flagged by at least one tool and then confirmed by a human reviewer.
Vulnerabilities that no tool detected are not included. As a result, all recall
figures in this part are upper bounds on the true recall.

\begin{table}[!t]
\caption{\ch{Production dataset, issue level, version 0.2.1. Verifier rows are modelled.}}
\label{tab:issue}
\centering
\footnotesize
\setlength{\tabcolsep}{3pt}
\begin{tabular}{@{}lrrrrrr@{}}
\toprule
\ch{Configuration} & \ch{TP} & \ch{FP} & \ch{FN} & \ch{\makecell[r]{Prec.\\(\%)}} & \ch{\makecell[r]{Rec.\\(\%)}} & \ch{\makecell[r]{$F_1$\\(\%)}} \\
\midrule
\multicolumn{7}{@{}l}{\ch{\emph{Without verifier}}} \\
\ch{Recall-first}           & \ch{18}   & \ch{1{,}515} & \ch{26}   & \ch{1.2}  & \ch{40.9} & \ch{2.3}  \\
\ch{Recall-first + Checkov} & \ch{35}   & \ch{1{,}572} & \ch{9}    & \ch{2.2}  & \ch{79.5} & \ch{4.2}  \\
\ch{Community baseline}     & \ch{24}   & \ch{443}     & \ch{20}   & \ch{5.1}  & \ch{54.5} & \ch{9.4}  \\
\addlinespace
\multicolumn{7}{@{}l}{\ch{\emph{With verifier (modelled)}}} \\
\ch{Recall-first}           & \ch{16.8} & \ch{206}     & \ch{27.2} & \ch{7.5}  & \ch{38.1} & \ch{12.6} \\
\ch{Recall-first + Checkov} & \ch{30.9} & \ch{234}     & \ch{13.1} & \ch{11.7} & \ch{70.3} & \ch{20.0} \\
\ch{Community baseline}     & \ch{20}   & \ch{74}      & \ch{24}   & \ch{21.3} & \ch{45.5} & \ch{29.0} \\
\bottomrule
\end{tabular}
\end{table}

Table~\ref{tab:issue} shows that recall and precision tell different parts of the story. The combined stack (the recall-first ruleset and the
infrastructure-as-code scanner) detects a larger proportion of confirmed issues
than the community baseline, both without the verifier (79.5\% compared with
54.5\%) and with it (70.3\% compared with 45.5\%). However, the baseline
performs better on precision and $F_1$. Without the verifier, it
produces roughly one-third as many FPs as the combined stack (443
compared with 1{,}572). Neither stack performs better in every respect: the
combined stack detects more issues, while the baseline produces fewer false
alarms.

\paragraph{Limitations of Accuracy as a Comparative Metric}
Accuracy is left out of Table~\ref{tab:issue}, because it should not be used to compare the
results. In this evaluation, the set of sites is pooled from the findings of all
tools, so TNs are counted at non-vulnerable sites flagged by other
tools but not by the configuration being evaluated. This means that a tool can
receive credit for not reporting findings that were raised by its competitors,
rather than for correctly assessing the sites it examined.

For example, the baseline's accuracy of 95.0\% with the modelled verifier
mainly reflects that it did not report the FPs
produced by the recall-first ruleset. It does not necessarily mean that the
baseline correctly assessed each site. Similarly, the unverified recall-first
ruleset has an accuracy of 20.8\% largely because it produces many findings;
this low value reflects its number of findings rather than incorrect
assessments of the issues it examined.
The distortion
cannot be repaired within this design (a meaningful accuracy would require a denominator of every location examined, which is unbounded), so precision,
recall, and $F_1$ carry the comparison, and accuracy is excluded from every claim in this study.

\paragraph{The Operational Comparison}
The Semgrep Community ruleset is distributed as a single-stage system. Its rules
generate findings, and most users do not have a separate verification stage to
filter them. For practitioners, the relevant comparison is therefore between the
community baseline without verification and the two-stage stack used
in the deployed platform. The latter combines the recall-first ruleset, the
infrastructure-as-code scanner, and the verifier (Figure~\ref{fig:deploy}). Both
configurations are reported in Table~\ref{tab:issue}.

In this comparison, the two-stage stack detects 70.3\% of the confirmed issues,
compared with 54.5\% for the baseline. It also produces fewer false positives:
234 compared with 443 for the baseline, or roughly half as many. Its
issue-level precision is higher, at 11.7\% compared with 5.1\%. The two-stage
stack therefore achieves both higher recall and fewer false positives. It is the
only pair of configurations evaluated in this study that shows both
improvements at the same time. However, 2 points should be considered when
interpreting these results. The verifier results on this dataset are modelled
rather than measured, and, as noted in the experimental setup, the production dataset counts as in-sample evidence.

The results for the baseline with the verifier are also included, but this
configuration serves as a control rather than a realistic deployment scenario.
Applying the same verifier (Stage 2 in Figure~\ref{fig:arch}) to the community
baseline, for which it was not specifically designed, helps show whether the
verification stage can work with different rulesets rather than only with the
recall-first ruleset (Section~\ref{sec:rq4}). This configuration is not
available to Semgrep Community users and is therefore not the main point of
comparison for practitioners.

Including this control is still important. Without it, the claim that the
verifier is independent of the ruleset would lack supporting evidence. It also
provides a more demanding comparison for the recall-first ruleset, since
applying the verifier to the baseline widens rather than narrows the precision
gap.
\paragraph{Location of the Detection Advantage}
Table~\ref{tab:surface} splits the confirmed issues by surface, and this is where
the recall claim acquires its statistical weight. For application code, the recall-first ruleset detects 18 of the 20 confirmed issues, while the baseline detects only 6. An exact two-sided McNemar test was used to assess whether this difference could be due to chance. The test gives $p = 0.0042$, which is below the conventional significance threshold of 0.05. This provides statistical evidence that the 2 rulesets differ in their detection performance on application code.

When all 44 confirmed issues are considered, including infrastructure-related issues, the combined stack (the recall-first ruleset and the infrastructure-as-code scanner) detects 79.5\% of the issues without the verifier, compared with 54.5\% for the baseline. However, this difference is not statistically significant ($p = 0.061$). The small sample of 44 issues limits the strength of the statistical evidence.

Taken together, the results provide statistical support for the recall advantage on application code. Across the full set of issues, the combined stack still detects a larger proportion, but the difference does not reach statistical significance.

\begin{table}[!t]
\caption{Share of confirmed issues detected per surface, without the verifier.}
\label{tab:surface}
\centering
\footnotesize
\setlength{\tabcolsep}{3pt}
\begin{tabular}{@{}lrrrr@{}}
\toprule
Surface & \makecell[r]{Vulner-\\abilities} & \makecell[r]{Recall-\\first} & \makecell[r]{Recall-first\\+ Checkov} & \makecell[r]{Community\\baseline} \\
\midrule
\makecell[l]{Application code\\(Go/TypeScript/Python)} & 20 & \textbf{18 (90\%)} & \textbf{18 (90\%)} & 6 (30\%) \\
\makecell[l]{Infrastructure,\\CI, config}             & 24 & 0 (0\%) & 17 (71\%) & \textbf{18 (75\%)} \\
\midrule
\textbf{Total} & \textbf{44} & 18 (41\%) & \textbf{35 (79.5\%)} & 24 (54.5\%) \\
\bottomrule
\end{tabular}
\end{table}

The application-code issues that the recall-first ruleset found, but the baseline did not, include authentication tokens written to \texttt{localStorage} at 8 production sites,
a bypassable regex-only HyperText Markup Language (HTML) sanitiser feeding
\texttt{dangerouslySetInnerHTML}, a hardcoded Django \texttt{SECRET\_KEY},
\texttt{DEBUG = True}, \texttt{ALLOWED\_HOSTS = ['*']}, and an
\texttt{http.Server} with no timeouts. The recall-first ruleset scores 0 outside application code because it ships no Dockerfile, Terraform, GitHub Actions, or nginx rules, and the
baseline's recall advantage is almost entirely attributable to this
difference in coverage.

Checkov misses 7 of the 24 infrastructure issues, and none of the 7 is a failure inside a file Checkov checked. Two are Terraform resources where the developers added a \texttt{\#checkov:skip} comment, which switches that check off, with a written reason accepting the risk; the independent re-review in Section~\ref{sec:threats} later judged both to be intended. One is an nginx configuration file, a format Checkov does not support. One is Transport Layer Security (TLS) key material committed in a \texttt{.pem} file, which is a task for secret detection rather than infrastructure-as-code scanning. The remaining 3 are GitHub Actions workflows that point to external actions by a version tag that can be moved, rather than by a fixed commit; Checkov can scan workflow files, but they were not included in this run.
\FloatBarrier
\subsubsection{Real CVEs}\label{sec:cve}
\ch{The evaluation on real CVEs provides a complementary assessment of
ruleset performance using a ground truth established by maintainers
rather than by tool output.}

The production dataset measures the proportion of previously identified
issues detected by each stack. It cannot, however, determine how many
vulnerabilities from a fixed list of real vulnerabilities each ruleset
detects, because its denominator is built from tool output. The CVE dataset
supplies that denominator and, with it, the negative sample the production dataset
lacks.

The recall-first ruleset detects 1.66 times as many of the 319 eligible CVEs as the baseline and
discriminates 1.69 times as many, as shown in Table~\ref{tab:cve}. Both differences are
significant by a wide margin \ch{in a paired two-sided exact McNemar test}, a margin the 44-issue pool could not reach for
the full stack.

\begin{table}[!t]
\caption{319 eligible CVEs, scorer v2. Discordant: recall-first only / baseline only.}
\label{tab:cve}
\centering
\footnotesize
\setlength{\tabcolsep}{3pt}
\begin{tabular}{@{}lrrrl@{}}
\toprule
Measure & \makecell[r]{Recall-first\\ruleset} & \makecell[r]{Community\\baseline} & \makecell[r]{Discor-\\dant} & $p$ \\
\midrule
Detection      & \textbf{121 (37.9\%)} & 73 (22.9\%) & 64 / 16 & $\approx 6\!\times\!10^{-8}$ \\
\makecell[l]{Discrimi-\\nation} & \textbf{71 (22.3\%)}  & 42 (13.2\%) & 35 / 6  & $\approx 5\!\times\!10^{-6}$ \\
\bottomrule
\end{tabular}
\end{table}

The paired test assumes that each CVE is an independent case. This would not hold if several CVEs came from the same repository, because they would share code and coding style. Every CVE on which the 2 rulesets disagree comes from a different repository (80 for detection, 41 for discrimination), so no single repository drives either result. Other forms of dependence between CVEs were not tested.

\paragraph{Controls on the Source of the Advantage}\label{sec:controls}
Four controls test whether the detection advantage of 121 against 73 CVEs comes from the rules themselves rather than from the engine or a single part of the ruleset (Table~\ref{tab:controls}).

The engine does not explain the lead: on the baseline's engine, the recall-first ruleset detects almost the same CVEs as on its own, with the 2 runs differing on only 9 of them (5 against 4).

The low-confidence tier contributes substantially but is not the whole
result. Removing the \texttt{-audit} companions reduces the detection
count by 23, resulting in a smaller but still significant lead.

The result belongs to the broad catalog, not to the reviewed subset.
Filtering the same stored findings to the 30 framework-handler rules of the
reviewed pack \ch{(reviewed only by an AI agent, with no
independent human review)} leaves 2 detections and 1 discrimination. This distinction is stated
explicitly to clarify that the reported results reflect the coverage of the
full rule catalog rather than that of the reviewed pack.

\begin{table}[!t]
\caption{Controls on the CVE result. Detected counts, 319 eligible.}
\label{tab:controls}
\centering
\footnotesize
\setlength{\tabcolsep}{4pt}
\begin{tabular}{@{}p{0.50\columnwidth}rl@{}}
\toprule
Comparison & Detected & $p$ \\
\midrule
Deployed: each ruleset on its own engine     & 121 vs.\ 73  & $5.9\!\times\!10^{-8}$ \\
Same engine: both rulesets on one engine     & 120 vs.\ 73  & $9.4\!\times\!10^{-8}$ \\
Recall-first set without its audit tier      &  98 vs.\ 73  & 0.0026 \\
Recall-first set, engine swapped             & 120 vs.\ 121 & 1 \\
Filtered to the reviewed pack     &   2 vs.\ 121 & N/A \\
\bottomrule
\end{tabular}
\end{table}

\paragraph{Coverage Shortfall Common to Both Rulesets}
Table~\ref{tab:cveclass} breaks down the CVE detection and discrimination results by weakness class. Both the recall-first ruleset and the community baseline perform poorly on several classes that SAST tools are generally expected to detect. Path traversal is the largest class, comprising 45 entries.
The recall-first ruleset detects 18 of these entries but discriminates only
4, with 10 of its detections also firing at the fixed site. In comparison,
the baseline detects 5 entries and discriminates none. Cross-site scripting (XSS), at 25 entries, is 1 against 3 detected, and those 2
classes hold 70 of the 319 entries. Discrimination is 0 for both rulesets on
unsafe reflection, hard-coded
secrets, and Lightweight Directory Access Protocol (LDAP) injection.

By ecosystem, the recall-first ruleset leads on both measures everywhere, but the margins vary
sharply. JavaScript and TypeScript are the largest ecosystems with 84 entries and the
weakest for both (21 against 13 detected). Python at 82 entries is the one place
the baseline is competitive on discrimination (33 against 30). Go shows the
widest detection gap (13 against 2). Overall, when weighted
by ecosystem usage, discrimination remains higher for the recall-first
ruleset at 21.6\%, compared to 12.5\% for the baseline.

\begin{table}[!h]
\caption{CVEs by weakness class, $n \geq 11$. Detected / discriminated.}
\label{tab:cveclass}
\centering
\small
\begin{tabular}{lrcc}
\toprule
Class & $n$ & Recall-first & Community baseline \\
\midrule
Path traversal     & 45 & \textbf{18} / 4 & 5 / 0 \\
SQL injection      & 38 & \textbf{14} / 7 & 8 / 4 \\
Command injection  & 29 & \textbf{15} / 11 & 10 / 9 \\
Code injection     & 27 & \textbf{15} / 14 & 11 / 11 \\
Deserialization    & 26 & 12 / \textbf{10} & \textbf{13} / 5 \\
XSS                & 25 & 1 / 1 & \textbf{3} / 1 \\
\makecell[l]{XXE \scriptsize{(XML external entity)}}                & 22 & \textbf{9} / 4 & 1 / 1 \\
SSRF               & 20 & \textbf{10} / 6 & 2 / 1 \\
ReDoS              & 19 & 2 / 1 & 2 / 0 \\
Prototype pollution& 11 & 1 / 0 & \textbf{2} / 1 \\
\bottomrule
\end{tabular}
\end{table}

\paragraph{Ablation Against Version 0.3.0}\label{sec:ablation}
Version 0.3.0 of the recall-first ruleset (the version measured in Section~\ref{sec:prod}) was re-run on the same 319 CVEs with identical engine, settings, and scorer. Detection rose from
96 to 121. Without the \texttt{-audit} tier, it rose from 96 to 98
($p = 0.5$). The version-over-version gain is almost entirely a low-confidence
rule tier that did not exist in version 0.3.0, and FPs at the fixed site rose
from 47 to 65 over the same interval.

All 25 newly detected cases were individually examined rather than
reporting only the difference in detection counts. Of these, 20 were
genuine detections in which the rule flagged the actual sink on the
vulnerable line, while 2 were weak detections that flagged a nearby
file operation rather than the call modified by the fix. The remaining
3 were coincidental detections, credited to rules describing different
weaknesses. Notably, 23 of the 25 newly detected cases were attributable
exclusively to the audit tier.

Two observations from that review bear on the architecture rather than on version 0.4.1.

\begin{enumerate}
    \item \textbf{The rules frequently do not recognise the fix:}
    In 11 of the 25 newly detected cases, the rule still fires on the
    fixed code because it does not model the containment check,
    sanitiser, or wrapper added by the maintainers. \ch{Counted per fixed
    site, the 23 cases detected only by the audit tier account for 16 of
    the 18 additional FPs, because a case can draw an FP at its fixed site
    even when it is not classed as persisting.}

    \item \textbf{Framework gating does not hold for the audit tier:}
    Rules named for Fastify, Koa, NestJS, Next.js, and ASP.NET Core
    fire in command-line tools and libraries that use none of these
    frameworks. This corresponds to failure mode D3 identified in
    Section~\ref{sec:taxonomy}, which reappears in a tier added after
    that audit.
\end{enumerate}

The honest summary is that version 0.4.1 of the recall-first ruleset detects more real vulnerabilities than version 0.3.0 on
this dataset, with most of the additional
detections pointing at the real sink. However, this gain is in-sample,
as the audit tier was built against this dataset.

\subsubsection{Pre-Registered Held-Out Sample}\label{sec:heldout}
\ch{The detection advantage observed in the 2 preceding datasets
provides evidence in support of RQ1. However, as both datasets were
consulted during rule development, neither can establish whether this
advantage generalises to unseen vulnerabilities. To address this
remaining question, a pre-registered held-out sample was constructed
and evaluated after the ruleset was frozen.}

\paragraph{Protocol and Sample Construction}
\ch{The protocol and the random seed were written and committed first. The protocol was drafted on 20 November 2026 and its sampling design fixed on 21 November, with seed 20261120. The low-noise edition was then frozen as commit \texttt{14fd961} on 22 November and pushed to GitHub the same day. Only afterwards was the sample drawn,
labelled and scanned.}

\ch{The pool comprised 16,406 public advisories carrying a fix commit. Every
vulnerability and every repository appearing in the development dataset of
Section~\ref{sec:cve}, along with every repository of an earlier pilot was removed. Retaining 1 entry per repository left 3,779 candidates. Advisories were then
drawn in a seeded order per ecosystem under a fixed ecosystem quota, with no
filter on weakness class at sampling time and a ceiling of 20\% of the
sample on any one class. This ceiling was not reached, as it permitted 51 cases while the largest class contained 41. This design distinguishes the sample from the development dataset, which was assembled by preferring classes the ruleset covers; Section~\ref{sec:heldout-gitlab} shows that preference materially
flattering one of the baselines.}

\ch{Table~\ref{tab:funnel} records the selection funnel. Of 608 usable
candidates, 319 were judged outside the reach of any pattern or single-file
analysis, indicating that roughly half of real vulnerabilities carrying
a clean fix commit cannot be detected by this class of tool, irrespective
of rule quality. Consequently, the recall results reported below are
based only on cases within the scope of this analysis.}

\begin{table}[!h]
\caption{\ch{Selection funnel for the held-out sample.}}
\label{tab:funnel}
\centering
\small
\begin{tabular}{lrp{0.42\columnwidth}}
\toprule
\ch{Outcome} & \ch{Cases} & \ch{Meaning} \\
\midrule
\ch{Unusable}   & \ch{90}  & \ch{version bump, no scanned source changed, additions only, or unfetchable} \\
\ch{Out of scope} & \ch{319} & \ch{a real fix, but not visible to a pattern or single-file tool} \\
\ch{Labellers disagree} & \ch{37} & \ch{retained for human review, not scored} \\
\ch{Scored}     & \ch{252} & in-scope, and both labellers agree on the vulnerable line \\
\bottomrule
\end{tabular}
\end{table}

\ch{Each candidate was labelled twice and independently, for eligibility and for
the vulnerable site, by AI agents running \texttt{claude-mythos-5-2} (823 of the 843 candidates, including 249 of the 252 scored cases) or \texttt{claude-fable-5-2} (the other 20), following a written rubric. The 2 passes
agreed on 795 of 843 decisions (94.3\%), with a Cohen's kappa of \mbox{$\kappa = 0.91$}. Kappa measures agreement after removing the agreement expected by chance, where 1 means perfect agreement and 0 means no better than chance. Only cases both passes accepted,
with the same site, were scored. As discussed in
Section~\ref{sec:threats}, this level of agreement reflects the
reproducibility of the rubric rather than necessarily establishing the
correctness of the labels.}

\paragraph{Two Editions of the Ruleset}
The November 2026 precision audit produced a second configuration of the
same rules, and both are reported throughout this part. The
\emph{high-sensitivity} edition (version 0.4.1, 2{,}070 rules) fires wherever a function parameter can reach a
dangerous call. The \emph{low-noise} edition (version 0.4.1 low-noise, 2{,}065 rules) applies the audited gating by
requiring that a rule fires only where the file demonstrably uses the
framework and the value originates in a request, with each site reported
once rather than once per rule. Section~\ref{sec:audit} reports what the audit changed and what it cost.

\paragraph{Results on the Held-Out Sample}
Table~\ref{tab:heldout} shows that the detection advantage also holds for vulnerabilities that were not used during rule development. Both recall-first editions detect about 1.7 to 1.8 times as many vulnerabilities as the community baseline, while achieving similar precision. \ch{In this table, a TP is a right-family finding at the vulnerable site and an FP is a right-family finding at the same site after the fix. Detection could not be decided in 16 cases for the recall-first editions and 7 for the baseline, and these cases are not counted.} This means that, on the held-out sample, the additional detections do not come with a measurable loss in precision at the annotated site level. Precision is 60.0\% for both, with Wilson 95\% intervals of 51.2--68.2\% and 48.3--70.7\%, so the data show similar rather than identical precision, while the recall intervals do not overlap (26.2--38.0\% against 12.9--22.4\%). On the stricter measure, a detection that also falls silent after the fix, the high-sensitivity edition scores 31 against 17 for the baseline (19 against 5 discordant cases, $p = 0.007$) and the low-noise edition 34 against 17 ($p = 0.0009$). If undecidable cases are counted as misses, so that all 3 share the denominator of 252, recall is 29.8\% and 28.6\% against 16.7\%, a ratio of 1.79 rather than 1.86.

The low-confidence audit tier accounts for a large part of this improvement. When it is removed, both editions detect the same number of vulnerabilities, and their lead over the baseline becomes smaller, although they still detect more. The engine control leaves the baseline results almost unchanged, indicating that the difference comes from the rules rather than the engine. Despite this advantage, the overall detection level remains modest: even the strongest configuration detects fewer than one-third of the in-scope vulnerabilities.

Paired exact McNemar tests across the 252 cases show that both editions detect significantly more vulnerabilities than the baseline. The high-sensitivity edition gives $p = 0.00002$, while the low-noise edition gives $p = 0.00005$. Both values are well below the conventional significance threshold of 0.05. However, the difference between the 2 editions is not statistically significant ($p = 0.45$). There is therefore insufficient evidence to conclude that either edition detects more vulnerabilities than the other.

\ch{The advantage is not uniform (Table~\ref{tab:heldouteco}). It comes from the 4 largest ecosystems, while the baseline detects more on Packagist (6 against 4) and the smaller ecosystems are tied or near zero. By weakness class, the recall-first ruleset leads on path traversal (11 against 1), zip slip (8 against 0) and command injection (8 against 2), while the baseline leads on cross-site scripting (13 against 7).}

Removing the audit tier removes 16 detections from the high-sensitivity edition and 13 from the low-noise edition, including 5 and 7 credited detections. Because removing rules can only remove detections, these counts measure the size of the tier's contribution rather than test a hypothesis. They show that the tier adds detections on data that was not used to develop it.

\begin{table}[!h]
\caption{\ch{Held-out sample, 252 vulnerabilities, site level.}}
\label{tab:heldout}
\centering
\small
\begin{tabular}{lrrrrr}
\toprule
\ch{Configuration} & \ch{TP} & \ch{FP} & \ch{Precision} & \ch{Recall} & \ch{\mbox{$F_1$}} \\
\midrule
\ch{High-sensitivity}      & \ch{\textbf{75}} & \ch{50} & \ch{60.0\%} & \ch{\textbf{31.8\%}} & \ch{\textbf{0.416}} \\
\ch{\quad without audit tier} & \ch{59} & \ch{39} & \ch{60.2\%} & \ch{25.0\%} & \ch{0.353} \\
\ch{Low-noise}             & \ch{72} & \ch{44} & \ch{\textbf{62.1\%}} & \ch{30.5\%} & \ch{0.409} \\
\ch{\quad without audit tier} & \ch{59} & \ch{37} & \ch{61.5\%} & \ch{25.0\%} & \ch{0.355} \\
\ch{Community baseline}    & \ch{42} & \ch{28} & \ch{60.0\%} & \ch{17.1\%} & \ch{0.267} \\
\ch{\quad engine control}  & \ch{43} & \ch{28} & \ch{60.6\%} & \ch{17.5\%} & \ch{0.271} \\
\bottomrule
\end{tabular}
\end{table}

\paragraph{The Advantage Transfers but the Absolute Level Does Not}
\label{sec:transferresult}

\begin{table}[!h]
\caption{\ch{Held-out detections by ecosystem.}}
\label{tab:heldouteco}
\centering
\small
\begin{tabular}{lrrrr}
\toprule
\ch{Ecosystem} & \ch{Cases} & \ch{\makecell[r]{High-\\sensitivity}} & \ch{Low-noise} & \ch{Baseline} \\
\midrule
PyPI      & 48 & 21 & 21 & 14 \\
npm       & 48 & 21 & 18 & 11 \\
Maven     & 40 & 14 & 15 &  5 \\
Go        & 40 & 11 & 11 &  3 \\
Packagist & 32 &  4 &  5 &  6 \\
RubyGems  & 16 &  2 &  0 &  1 \\
crates.io & 16 &  1 &  1 &  1 \\
NuGet     & 12 &  1 &  1 &  1 \\
\midrule
Total     & 252 & 75 & 72 & 42 \\
\bottomrule
\end{tabular}
\end{table}

Table~\ref{tab:transfer} compares recall on the development dataset (Section~\ref{sec:cve}) with recall on the held-out sample. \ch{Recall excludes undecidable cases, leaving 293, 297 and 315 decided cases on the development dataset and 236, 236 and 245 on the held-out sample for the high-sensitivity edition, the low-noise edition and the baseline, and the ratio uses the high-sensitivity edition.} The comparison supports 2 separate conclusions.

\begin{enumerate}
    \item \textbf{The absolute recall level does not transfer.} Recall falls by roughly a quarter to a third for every ruleset, including the baseline. Any recall figure measured on a development dataset therefore overstates performance on new vulnerabilities, for the baseline as much as for the recall-first ruleset.

    \item \textbf{The relative advantage does transfer.} The baseline was never tuned on either dataset, so its 28\% fall shows how much harder the held-out sample is, not an effect of tuning. The recall-first editions fall by a similar amount, 24\% and 31\%. If their development advantage had come from tuning on the development data, their recall would have fallen much further than the baseline's. Instead, the ratio of the high-sensitivity edition to the baseline rises from 1.76 to 1.86 (1.79 if undecidable cases count as misses), so the advantage is a property of the rules rather than of the dataset used to develop them.
\end{enumerate}

\begin{table}[!h]
\caption{\ch{Recall on the development dataset against the held-out sample.}}
\label{tab:transfer}
\centering
\small
\begin{tabular}{lrrr}
\toprule
\ch{Ruleset} & \ch{Development} & \ch{Held-out} & \ch{Relative fall} \\
\midrule
\ch{High-sensitivity}   & \ch{42.0\%} & \ch{31.8\%} & \ch{24\%} \\
\ch{Low-noise}          & \ch{44.4\%} & \ch{30.5\%} & \ch{31\%} \\
\ch{Community baseline} & \ch{23.8\%} & \ch{17.1\%} & \ch{28\%} \\
\midrule
\ch{Ratio to baseline} & \ch{1.76} & \ch{1.86} & \ch{--} \\
\bottomrule
\end{tabular}
\end{table}

\FloatBarrier
\subsubsection{A Second Baseline}\label{sec:heldout-gitlab}
To assess whether the observed detection advantage depends on the
choice of baseline, an additional community ruleset was included in
the held-out evaluation.

\ch{A second community ruleset, the SAST rules of a commercial platform
vendor, was scored on the identical 252 cases. The ruleset detected 22 cases, behind the community
baseline's 42 and the recall-first editions' 72 and 75, at an
indistinguishable precision of 59.5\%. Of its 22 detections,
21 were also made by the recall-first set and 17 by the community
baseline, with only 1 case unique to the second baseline.}

\ch{Three factors should be considered when interpreting this comparison,
particularly because the results were favourable to the recall-first ruleset.}

\begin{enumerate}
    \item \ch{Of the 214 vendored rules in the recall-first set, 165 were incorporated
    from the second baseline's repository, 139 under MIT and 26 under Apache-2.0.
    Part of the overlap in detections between the recall-first ruleset
    and the second baseline is therefore expected due to their shared rules.}

    \item \ch{In 7 held-out cases, the second baseline reported a finding
    on the vulnerable line that was not credited because the rule's
    weakness tag belonged to a different family. Approximately 4 of
    these findings could reasonably be considered detections of the
    correct weakness. This would raise the second baseline's detection
    count to approximately 26 without changing the ordering of the
    rulesets. The same check was applied to the community baseline and
    identified approximately 3 additional detections.}

    \item \ch{The second baseline's rules date from November 2026, while
    the community baseline is a June 2026 snapshot. This difference in
    release dates should be considered when interpreting the results,
    as the rulesets may reflect different levels of development and
    vulnerability coverage at the time of evaluation.}
\end{enumerate}

\ch{The comparison also illustrates the effect of dataset construction
discussed in Section~\ref{sec:heldout}. On the development dataset, this second baseline scores
64 detections against the community baseline's 75, a difference that is not
statistically distinguishable. On the held-out sample, drawn without regard to
weakness class, it scores 22 against 42. The development dataset was assembled by preferring classic
weakness classes, which therefore favoured the second baseline, as its
rules largely flag dangerous calls wherever they appear. However, it
detected none of the 41 XSS cases, 30 path-traversal cases, or 16
server-side request forgery cases in the held-out sample. These results demonstrate how selecting a dataset based on weakness classes can bias the comparison of detection performance between rulesets.}

\FloatBarrier

\subsection{RQ2: Distinguishing a Vulnerability from Its Fix}\label{sec:rq2}
RQ2 asks whether a rule that fires on vulnerable code goes quiet once the fix is applied; a rule that keeps firing on the fixed code is matching the shape of the code rather than the vulnerability. The CVE dataset answers this directly, because every vulnerability comes with its maintainer's fix (Table~\ref{tab:cve}). The held-out sample applies the same test: its FPs in Table~\ref{tab:heldout} are findings that still fire at the site after the fix.

Of the 121 CVEs detected by the recall-first ruleset, 71 were discriminated,
32 had a detecting rule that continued to fire at the fixed site, and
17 could not be judged because the post-fix scan was incomplete. In
1 case, the fix removed the annotated vulnerable site entirely.
Of the 73 CVEs detected by the baseline, the corresponding counts
were 42, 21, 9, and 1, respectively.

The gap between detection and discrimination is a central finding
of this study and reveals limitations in both rulesets.
While the recall-first ruleset achieved a detection rate of 37.9\%,
its discrimination rate was only 22.3\%. Roughly a quarter of its
detections persisted after the fix, indicating that the rules matched
code patterns common to both the vulnerable and fixed versions without
recognising the conditions that made the original code vulnerable. At site level, 65 fixed sites still draw a right-family finding (Table~\ref{tab:cvesite}), more than the 32 detections classed as persisting, because a detection counts as discriminated when at least one of its rules falls silent, even if another still fires. The site-level FPR is therefore the stricter view of the same behaviour.

At site level (Table~\ref{tab:cvesite}), the precision gap is 1.3 points in the
baseline's favour and the $F_1$ gap is 15.1 points in the recall-first ruleset's favour. The recall-first ruleset also fires at the fixed site about twice as often as the baseline (FPR 21.8\% against 11.9\%). This is the same shape-matching that separates detection from discrimination, but measured on the fixed code rather than on the vulnerable code. Site-level recall (39.9\%, Table~\ref{tab:cvesite}) is higher than CVE-level detection (37.9\%, Table~\ref{tab:cve}) because vulnerabilities whose scan was incomplete are excluded from the site-level results but counted as misses in the CVE-level results.

\begin{table}[!t]
\caption{Site-level results, scorer v2. FP: right-family finding at the fixed site.}
\label{tab:cvesite}
\centering
\footnotesize
\setlength{\tabcolsep}{3pt}
\begin{tabular}{@{}lrrrrrrrr@{}}
\toprule
Ruleset & TP & FN & FP & TN & \makecell[r]{Rec.\\(\%)} & \makecell[r]{Prec.\\(\%)} & \makecell[r]{$F_1$\\(\%)} & \makecell[r]{FPR\\(\%)} \\
\midrule
Recall-first & 121 & 182 & 65 & 233 & \textbf{39.9} & 65.1 & \textbf{49.5} & 21.8 \\
Baseline     &  73 & 242 & 37 & 274 & 23.2 & \textbf{66.4} & 34.4 & \textbf{11.9} \\
\bottomrule
\end{tabular}
\end{table}

\subsubsection{\ch{A Limitation of the Scoring Criterion, Stated in Advance}}
\ch{In 94 of the 252 cases, the maintainer's fix adds a check elsewhere and leaves the vulnerable line unchanged. A rule that reports that line both before
and after receives no credit under the discrimination criterion, although a
single-file analysis may be structurally unable to observe the new check. On
those 94 cases, detection and credited detection are 30 and 5, respectively, for the high-sensitivity edition, 27 and 5 for the low-noise edition, and 18 and 4 for the baseline. On the remaining 158 they are 45 and 26, 45 and 29, and 24 and 13. The criterion is therefore conservative, and uniform across rulesets.}

\subsection{RQ3: Precision Cost and What the Verifier Recovers}\label{sec:rq3}
\ch{The precision cost of the recall-first design is assessed in terms of
the findings that a reviewer must examine.}

Table~\ref{tab:finding} reports the evaluation results at the level
of individual findings presented to the reviewer. \ch{Recall is not reported at this unit, because each tool has a different denominator. Rows with the verifier are modelled from the retention rates in Section~\ref{sec:rq4}, so after rounding TP and FP may not add up to the number of reports.}

\begin{table}[!h]
\caption{Production dataset, finding level. Verifier rows are modelled.}
\label{tab:finding}
\centering
\small
\begin{tabular}{llrrrr}
\toprule
Configuration & Verifier & Reports & TP & FP & Precision \\
\midrule
Recall-first set  & no  & 2{,}167 & 134 & 2{,}033 &  6.2\% \\
Recall-first set  & yes &    401  & 125 &    276  & 31.1\% \\
IaC scanner       & no  &    111  &  50 &     61  & 45.0\% \\
IaC scanner       & yes &     72  &  42 &     31  & 57.7\% \\
Combined stack    & no  & 2{,}278 & 184 & 2{,}094 &  8.1\% \\
Combined stack    & yes &    473  & 166 &    307  & 35.2\% \\
Community base.   & no  &    768  &  88 &    680  & 11.5\% \\
Community base.   & yes &    187  &  73 &    113  & 39.3\% \\
\bottomrule
\end{tabular}
\end{table}

After verification, the recall-first stack produced 473 reports requiring
review, of which 166 were genuine findings, compared to 187 reports and
73 genuine findings for the baseline. The stack therefore yielded
approximately $2.3\times$ as many genuine findings at $2.5\times$ the
triage load. Whether this is an acceptable trade-off depends on the
review capacity and priorities of the deployment environment, which
cannot be determined from the evaluation results alone.

\subsubsection{Dependence of Precision on the Unit of Analysis}
Three defensible precision comparisons disagree, and all 3 are reported rather than a single one being selected. At the issue level,
when comparing each system as it is actually deployed, the recall-first
ruleset achieved 11.7\% against 5.1\%, placing it ahead
(Table~\ref{tab:issue}, comparing the verified recall-first stack with
Checkov against the single-stage baseline). At the finding level, when
comparing the rulesets as distributed without verification, the ordering
was reversed, with precision of 6.2\% against 11.5\%
(Table~\ref{tab:finding}). After deduplication, the gap widened to 4.0\%
against 17.7\% (Table~\ref{tab:dedup}). Thus, which system appears to
perform better in terms of precision depends on the unit of analysis.
Overall, the recall-first ruleset identifies more genuine issues per unit of reviewer attention, while producing a
higher proportion of FPs at the individual report level,
and no single precision figure captures both facts. 

\subsubsection{Asymmetric Duplication Between Rulesets}
The recall-first ruleset repeats itself $1.411\times$ per site, and it repeats its TPs (35 confirmed-TP findings sit on 14 distinct sites). The baseline's security rules exhibit greater duplication ($1.62\times$),
particularly among FPs, with a single rule accounting for 269 false
findings on one line of a single HTML file.
Per-finding precision therefore flatters the recall-first ruleset and penalises the baseline.
Table~\ref{tab:dedup} compares the precision of both rulesets before
and after deduplication. Deduplication is a measurement correction,
not a remediation, and it lowers the recall-first ruleset's measured
precision and widens the gap.

\begin{table}[!h]
\caption{Per-finding precision before and after deduplication, with estimated intervals in brackets.}
\label{tab:dedup}
\centering
\small
\setlength{\tabcolsep}{4pt}
\renewcommand{\arraystretch}{1.15}
\begin{tabular}{@{}lrrrr@{}}
\toprule
 & \multicolumn{2}{c}{Recall-first} & \multicolumn{2}{c}{Community baseline} \\
\cmidrule(lr){2-3}\cmidrule(lr){4-5}
Level & Findings & Precision & Findings & Precision \\
\midrule
L0: as shipped
  & 2{,}167 & \makecell[r]{6.2\%\\{\footnotesize\ci{4.3}{8.7}}}
  & 768     & \makecell[r]{11.5\%\\{\footnotesize\ci{8.0}{15.7}}} \\
\makecell[l]{L1: redundant\\rules removed}
  & 2{,}117 & 5.5\% & 763 & 11.4\% \\
\makecell[l]{L2: single report\\per site}
  & 1{,}536 & \makecell[r]{4.0\%\\{\footnotesize\ci{2.6}{5.8}}}
  & 474     & \makecell[r]{17.7\%\\{\footnotesize\ci{12.3}{24.3}}} \\
\bottomrule
\end{tabular}
\end{table}
\subsection{RQ4: Verifier Behaviour across Datasets and Models}\label{sec:rq4}
\ch{This subsection answers RQ4 by measuring the verification stage against 3 datasets and 4 models rather than against its own verdicts.}

The verifier is the component on which the two-stage argument rests,
so its performance is assessed through 3 separate questions.
These concern whether the verifier's transfer rates remain consistent
when measured across all findings, whether these rates remain consistent
across different models, and whether the verifier retains findings at
vulnerable sites patched by maintainers. The results confirm the transfer
rates, show partial consistency across models, and reveal limitations
in retaining genuine findings.

\subsubsection{Transfer Rates Measured by Census}
Every modelled verifier row in Table~\ref{tab:issue} rests on 2 retention
rates originally estimated from $n{=}29$ and $n{=}552$. The verifier
was estimated to retain 93.1\% of TPs and 13.6\% of FPs.
To evaluate both rates, a census of all 4{,}962 findings raised by
version 0.4.0 of the recall-first ruleset on the same 11
repositories was conducted. All findings were processed through the
production harness, ensuring that each payload contained the
$\pm10$-line snippet and the dataflow trace. The resulting retention
rates are reported in Table~\ref{tab:verifier}.

\begin{table}[!h]
\caption{Verifier transfer rates, modelled against measured by census.}
\label{tab:verifier}
\centering
\small
\begin{tabular}{lrrl}
\toprule
Rate & Modelled & Measured & Sample \\
\midrule
Keeps a TP  & 93.1\% & \textbf{92.5\%}\ci{80}{97} & $n{=}40$ \\
Keeps an FP & 13.6\% & \textbf{3.7\%}\ci{3.2}{4.3} & $n{=}4{,}922$ \\
Clears an FP& 86.1\% & \textbf{96.3\%} & $n{=}4{,}922$ \\
\bottomrule
\end{tabular}
\end{table}

The measured TP retention rate of 92.5\% was within 1 percentage
point of the modelled rate of 93.1\%. However, the modelled FP
clearance rate underestimated the verifier's performance\ch{, as FP retention was 3.7 times lower than modelled (3.7\% against 13.6\%)}. The number
of findings decreased from 4{,}962 to 219, a 95.6\% reduction, at
the cost of 1 detected issue out of 17. The clearance rate treats every finding outside the 44 confirmed issues as false, although only 255 of the 4{,}962 findings were adjudicated by hand and the census itself surfaced 2 real vulnerabilities outside the pool.  Among the 255 findings that
also carried a hand-written adjudication, the verifier retained all
14 findings judged to be genuine. These results suggest that the
modelled rows in Table~\ref{tab:issue} underestimate verified
precision. However, the original estimates are retained because
the census used a later ruleset version, preventing a direct
correction of each row.

A single bias remains, and it runs in an undetermined direction. Findings that were not associated with any of the 44 confirmed
issues were classified as FPs. However, this pool does not necessarily
contain all existing vulnerabilities, as the same census identified
2 genuine vulnerabilities that were not included in the pool.
The measured FP retention rate of 3.7\% therefore includes both
actual FPs and genuine findings not recorded in the ground truth.

\subsubsection{Independence from the Ruleset}
When applied to the baseline's rules, the verifier exhibited similar
behaviour, with a TP retention rate (keep-TP) of 83.3\% and an FP
retention rate (keep-FP) of 16.7\% ($n{=}18/78$). This supports the
architecture-level conclusion that the second stage is a property
of the pipeline rather than a component specifically tuned to the
first stage. These results are also consistent with published findings,
as LLM4PFA reported retaining 42 of 45 TPs (93\%) while filtering
72--96\% of FPs~\cite{du2025llm4pfa}.

\subsubsection{Verifier Performance Against Fixing Commits}
\label{sec:verifier-cve}
The census asks whether each clearance was defensible on the evidence the
verifier had. The CVE dataset asks the harder question: does the verifier keep the
findings sitting on a line the maintainer actually patched? The same 1{,}213 frozen finding rows were run through 2 models, holding prompt, context, parser, discard policy, and scorer constant, and changing only the model and its API
(Table~\ref{tab:verifiercve}). \ch{These rows were scored under scorer v1 and have not been rescored under v2, so they are not comparable to Table~\ref{tab:cvesite}.}

\begin{table}[!h]
\caption{Verifier against 319 CVE fix commits, version 0.4.0, scorer v1, 1 run per model.}
\label{tab:verifiercve}
\centering
\footnotesize
\setlength{\tabcolsep}{4pt}
\begin{tabular}{@{}lrrrr@{}}
\toprule
Configuration & Recall & Prec. & $F_1$ & \makecell[r]{Real CVEs\\lost} \\
\midrule
Verifier off                      & 37.9\% & 53.3\% & \textbf{44.3\%} & N/A \\
\texttt{glm-5.3-flash}, deployed  & 31.7\% & 59.1\% & 41.2\% & 20 \\
\texttt{glm-5.3-flash}, gated     & 35.4\% & 56.2\% & 43.5\% & 8 \\
\texttt{gpt-6-luna}, deployed     & 35.7\% & 57.9\% & 44.2\% & 7 \\
\texttt{gpt-6-luna}, gated        & 36.1\% & 56.7\% & 44.1\% & 6 \\
\bottomrule
\end{tabular}
\end{table}

No configuration of either model achieved the raw ruleset's $F_1$ score.
However, the reduction in $F_1$ and the number of genuine detections
lost differed substantially between the 2 models.
\texttt{glm-5.3-flash} cleared 36 post-fix FPs but suppressed 20 genuine
detections, resulting in a reduction of 3.1 $F_1$ points. In comparison,
\texttt{gpt-6-luna} cleared 23 post-fix FPs and suppressed 7 genuine
detections, resulting in a reduction of 0.14 points, which a single
run cannot distinguish from zero. Every CVE lost by \texttt{gpt-6-luna}
was also lost by \texttt{glm-5.3-flash}.

This distinction matters when interpreting the earlier claim regarding
verifier performance. The conclusion that the verifier reduces overall
performance on real CVEs applies to \texttt{glm-5.3-flash}. With
\texttt{gpt-6-luna}, the verifier had a negligible effect on $F_1$,
trading 7 genuine detections for 23 cleared FPs. However, the direction
of the recall change was consistent across both models. Both reduced
recall and increased precision, and neither achieved a higher $F_1$
score than the unverified ruleset.

The 2 models agreed on the exact verdict for only 59.4\% of the
1{,}213 rows and on the keep-or-discard decision for 70.2\%.
\texttt{glm-5.3-flash} classified almost half of the findings as FPs
(594 of 1{,}213), while \texttt{gpt-6-luna} classified approximately
a quarter of the findings as FPs (313) and marked roughly twice as
many as uncertain. This explains why the latter retained more genuine
detections and cleared fewer FPs. Given the importance of the verification stage, an agreement rate of
only 70.2\% across models highlights a limitation of the architecture
rather than of either model individually.

The limitations of this experiment include the following.

\begin{itemize}
    \item Only 1 run was conducted per model.
    \item Variance across repeated runs was not measured.
    \item The 2 models were accessed through different APIs with
    different sampling controls.
\end{itemize}

\ch{The held-out experiment (Section~\ref{sec:heldoutverifier}) repeats each of 3 models 3 times. There, the \mbox{$F_1$} of a single ruleset varies by up to 2.8 points between runs of the same model, which suggests that the 0.14-point difference above lies within run-to-run variation.}

\subsubsection{A Withdrawn Result}
At $n{=}168$, the confidence gate scored 44.2\% against a raw 43.3\% and was
written up internally as taking the verifier from net-harmful to net-helpful. At
$n{=}319$, the same gate scores 43.5\% against a raw 44.3\%. The direction of the change was reversed, indicating that the original
$+0.9$ percentage-point difference was within sampling noise and should
not have been reported as a recommendation. It is withdrawn here rather than silently dropped, because the error (reading a sub-point difference on a half-sized dataset as a direction) is the most common one available in this kind of measurement.

\subsubsection{Causes of Discarded Vulnerabilities}
Examining \texttt{glm-5.3-flash}'s stated reasoning on all 59 rejected
TPs revealed a single dominant cause. The sink is located in a library,
while the attacker-controlled input originates from a caller in another
file. The model cannot establish whether the attacker-controlled input
reaches the sink from the context provided and therefore rejects the
finding by default. Three less common causes were also identified. 
\begin{enumerate}
    \item Data retrieved from storage was treated as trusted
    (second-order taint).

    \item A correct general statement about a framework default was
    applied to a case where the maintainer had implemented a fix.

    \item Manual bounds arithmetic was performed incorrectly.
\end{enumerate}

The architectural consequence is that both stages encounter the same
limitation in analysing dataflows across files. A 25-entry audit of
the rules' own misses attributed 44\% of the cases to library sinks
whose callers were located in another file. The engine cannot
reach those flows, and neither can the verifier. A single fix serves both (a caller-side entry-point index, or cross-file taint), and neither is a prompting change. Targeted instructions written against all 4 causes moved
\texttt{glm-5.3-flash} in the intended direction (+3.0 $F_1$ points on its
deployed policy, improving both columns) and still did not close the gap.
A policy layer cannot recover what the verdict lacks.

An important observation is that the verifier never increases recall.
Every verified row in Table~\ref{tab:issue} is at or below its raw
counterpart in terms of recall, and on the CVE dataset, every verified
row is below the unverified one. The recall advantage therefore belongs
to the ruleset, while the verifier trades recall for precision at a
rate that depends on both the model and the dataset used for evaluation.

\subsubsection{A Structural Boundary Condition on Verification}
The verifier clears over 96\% of SAST FPs but only half of
Checkov's. This is not a failure of the verifier, but a consequence of the
question it is asked.  The verifier assesses whether a finding is a
genuine instance of the issue described by the rule. However, Checkov's
FPs in this dataset are technically correct findings that do not
constitute security vulnerabilities. Examples include a missing
\texttt{HEALTHCHECK}, an \texttt{imagePullPolicy} that is not set to
\texttt{Always}, and the use of the default namespace. Since these
findings are technically correct, the verifier retains them. The same
effect appeared on the baseline's internationalisation rules.

This distinction limits the applicability of the architecture, as
the verifier can filter incorrect findings but cannot filter correct
findings that concern properties unrelated to security vulnerabilities. This is a ruleset-selection problem,
and no verification budget addresses it. Checkov's parameters rest on $n{=}12$ and
$n{=}20$ and are indicative only (keep-TP 83\%\ci{55}{95}, keep-FP
50\%\ci{30}{70}).

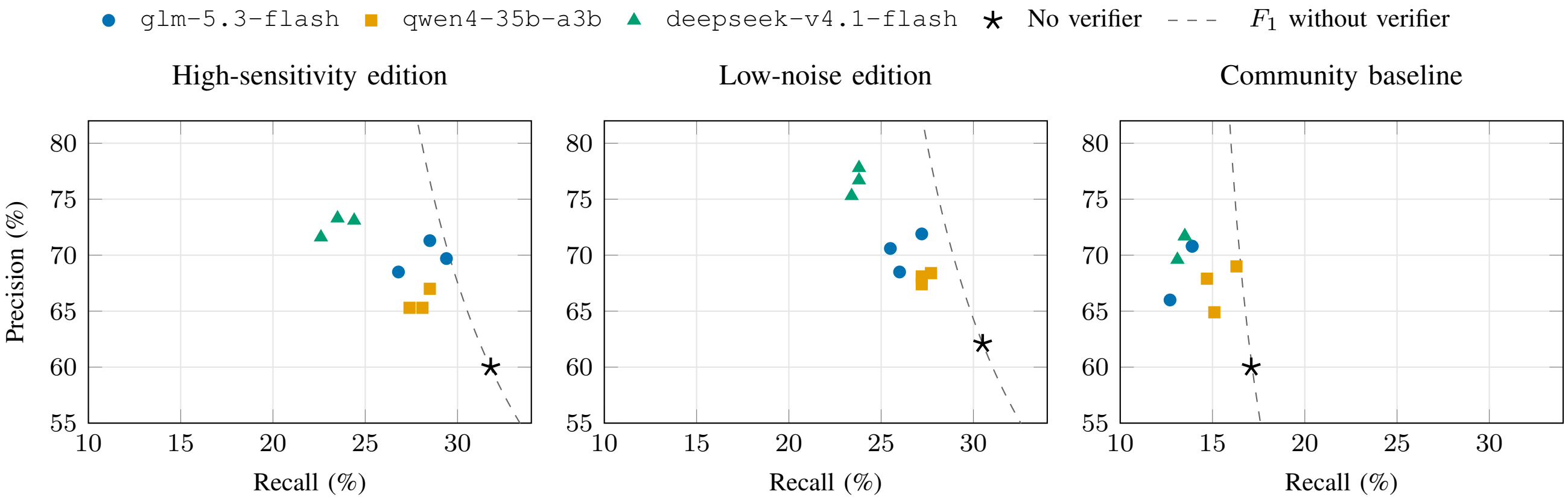
\begin{figure*}[!t]
\centering
\ch{\ref{prlegend}}\\[2pt]
\begin{tikzpicture}
\begin{groupplot}[
  group style={group size=3 by 1, horizontal sep=8mm},
  width=0.355\textwidth, height=0.27\textwidth,
  xmin=10, xmax=34, ymin=55, ymax=82,
  xtick={10,15,20,25,30}, ytick={55,60,65,70,75,80},
  xlabel={Recall (\%)}, ylabel={Precision (\%)},
  title style={font=\small, text height=1.6ex, text depth=0.4ex},
  label style={font=\footnotesize}, tick label style={font=\footnotesize},
  grid=major, grid style={black!10},
  clip=true,
  legend columns=5,
  legend style={font=\footnotesize, draw=none, column sep=6pt},
]
\nextgroupplot[title={High-sensitivity edition}, legend to name=prlegend]
\addplot[only marks, mark=*, mark size=1.8pt, color=vblue] coordinates {(28.5,71.3) (26.8,68.5) (29.4,69.7)};
\addlegendentry{\texttt{glm-5.3-flash}}
\addplot[only marks, mark=square*, mark size=1.7pt, color=vorange] coordinates {(28.5,67.0) (28.1,65.3) (27.4,65.3)};
\addlegendentry{\texttt{qwen4-35b-a3b}}
\addplot[only marks, mark=triangle*, mark size=2.2pt, color=vgreen] coordinates {(22.6,71.6) (23.5,73.3) (24.4,73.1)};
\addlegendentry{\texttt{deepseek-v4.1-flash}}
\addplot[only marks, mark=star, mark size=3pt, thick, color=black] coordinates {(31.8,60.0)};
\addlegendentry{No verifier}
\addplot[dashed, black!60, domain=27.0:34, samples=60] {100*0.4155*(x/100)/(2*(x/100)-0.4155)};
\addlegendentry{$F_1$ without verifier}
\nextgroupplot[title={Low-noise edition}, ylabel={}]
\addplot[only marks, mark=*, mark size=1.8pt, color=vblue] coordinates {(25.5,70.6) (26.0,68.5) (27.2,71.9)};
\addplot[only marks, mark=square*, mark size=1.7pt, color=vorange] coordinates {(27.2,68.1) (27.7,68.4) (27.2,67.4)};
\addplot[only marks, mark=triangle*, mark size=2.2pt, color=vgreen] coordinates {(23.4,75.3) (23.8,76.7) (23.8,77.8)};
\addplot[only marks, mark=star, mark size=3pt, thick, color=black] coordinates {(30.5,62.1)};
\addplot[dashed, black!60, domain=26.5:34, samples=60] {100*0.4091*(x/100)/(2*(x/100)-0.4091)};
\nextgroupplot[title={Community baseline}, ylabel={}]
\addplot[only marks, mark=*, mark size=1.8pt, color=vblue] coordinates {(13.9,70.8) (12.7,66.0) (13.9,70.8)};
\addplot[only marks, mark=square*, mark size=1.7pt, color=vorange] coordinates {(16.3,69.0) (14.7,67.9) (15.1,64.9)};
\addplot[only marks, mark=triangle*, mark size=2.2pt, color=vgreen] coordinates {(13.5,71.7) (13.5,71.7) (13.1,69.6)};
\addplot[only marks, mark=star, mark size=3pt, thick, color=black] coordinates {(17.1,60.0)};
\addplot[dashed, black!60, domain=15.7:34, samples=60] {100*0.2667*(x/100)/(2*(x/100)-0.2667)};
\end{groupplot}
\end{tikzpicture}
\caption{\ch{Precision against recall on the 252 held-out vulnerabilities, 1 point per run.}}
\label{fig:heldoutpr}
\end{figure*}

\subsubsection{\ch{The Verification Stage on Held-Out Data}}
\label{sec:heldoutverifier}
\ch{The verification stage was re-measured on the held-out sample with 3 models, each run 3 times on the same findings, under the deployed policy in which a finding is discarded only when the
model rejects it. Table~\ref{tab:heldoutverif} reports the outcome, and it
reproduces the pattern Section~\ref{sec:verifier-cve} found on the
development dataset on unseen data.}

\ch{While the ordering of the rulesets remains unchanged by verification, 3 observations can be drawn regarding its impact on detection and discrimination.}

\begin{enumerate}
    \item \ch{No run of any of the 3 models raises \mbox{$F_1$} (Figure~\ref{fig:heldoutpr}) on
    any ruleset. Every point in the figure lies below the dashed line, which marks the \mbox{$F_1$} of the ruleset without a verifier, and identical runs overlap. This matches the result on the development dataset,
    where neither \texttt{glm-5.3-flash} nor \texttt{gpt-6-luna} raised
    it (Section~\ref{sec:verifier-cve}), and now holds out-of-sample.}
    
    \item \ch{The verification stage removes findings as intended. Credited detections for the high-sensitivity edition rise from 31 to between 40 and 47 across all runs of the 3 models, and in its first run \texttt{glm-5.3-flash} rejected roughly two-thirds of findings on fixed code.}

    \item \ch{The cost of verification is observed on the vulnerable side, where \texttt{glm-5.3-flash}, in its first run, rejected 29\% of findings located on
    a known vulnerable line. Given 1 file and $\pm10$ lines of context,
    the model cannot establish that input reaches the sink and
    therefore rejects the finding. All 3 models pay this cost, and the high-sensitivity edition keeps only 53 to 69 of its 75 detected cases across the 9 runs (Table~\ref{tab:heldoutverif}).}
\end{enumerate}

\ch{Each model was run 3 times on the same findings at temperature 0.1 with reasoning switched off, and no verdict was reused between runs. Table~\ref{tab:heldoutverif} reports the range over the 3 runs. \texttt{qwen4-35b-a3b} and \texttt{deepseek-v4.1-flash} were reached through OpenRouter, each pinned to 1 provider so that every call reached the same deployment. The same keep-or-discard decision was made in all 3 runs for 76\% to 86\% of findings with \texttt{glm-5.3-flash}, 93\% to 95\% with \texttt{qwen4-35b-a3b}, and 93\% to 94\% with \texttt{deepseek-v4.1-flash}. Every observation above holds in every run. Part of \texttt{glm-5.3-flash}'s lower agreement may come from changes on the provider's side, because its first run was made on 23 November and the other 2 on 9 December.}

\ch{Separated by side, the 3 models keep 71\% to 92\% of the recall-first ruleset's detections and clear 30\% to 64\% of its findings at fixed sites, as derived from Table~\ref{tab:heldoutverif}. These rates describe the hardest setting for a verifier. Each site appears once vulnerable and once fixed, so half of all sites are vulnerable, and every negative is the fixed twin of a true positive. On production code, where about 6\% of raw findings are real and most noise lies in unrelated code, the census measured 92.5\% retention and 96.3\% clearance (Table~\ref{tab:verifier}). Neither setting shows how a verifier given more context would perform, because the deployed verifier sees 1 file and $\pm10$ lines.}

\begin{table}[!h]
\caption{\ch{Verification on the held-out sample, range over 3 runs per model.}}
\label{tab:heldoutverif}
\centering
\footnotesize
\setlength{\tabcolsep}{3pt}
\begin{tabular}{@{}lrrrr@{}}
\toprule
\ch{Verifier} & \ch{TP} & \ch{Prec.} & \ch{\mbox{$F_1$}} & \ch{Credited} \\
\midrule
\multicolumn{5}{@{}l}{\ch{\emph{High-sensitivity edition}}} \\
\ch{none}                          & \ch{75}     & \ch{60.0\%}       & \ch{\textbf{0.416}} & \ch{31} \\
\ch{\texttt{glm-5.3-flash}}        & \ch{63--69} & \ch{68.5--71.3\%} & \ch{0.385--0.413}   & \ch{40--47} \\
\ch{\texttt{qwen4-35b-a3b}}        & \ch{64--67} & \ch{65.3--67.0\%} & \ch{0.386--0.400}   & \ch{40--41} \\
\ch{\texttt{deepseek-v4.1-flash}}  & \ch{53--57} & \ch{71.6--73.3\%} & \ch{0.344--0.365}   & \ch{40--43} \\
\addlinespace
\multicolumn{5}{@{}l}{\ch{\emph{Low-noise edition}}} \\
\ch{none}                          & \ch{72}     & \ch{62.1\%}       & \ch{0.409}          & \ch{34} \\
\ch{\texttt{glm-5.3-flash}}        & \ch{60--64} & \ch{68.5--71.9\%} & \ch{0.375--0.395}   & \ch{39--43} \\
\ch{\texttt{qwen4-35b-a3b}}        & \ch{64--65} & \ch{67.4--68.4\%} & \ch{0.388--0.394}   & \ch{42--43} \\
\ch{\texttt{deepseek-v4.1-flash}}  & \ch{55--56} & \ch{75.3--77.8\%} & \ch{0.357--0.365}   & \ch{41--42} \\
\addlinespace
\multicolumn{5}{@{}l}{\ch{\emph{Community baseline}}} \\
\ch{none}                          & \ch{42}     & \ch{60.0\%}       & \ch{0.267}          & \ch{17} \\
\ch{\texttt{glm-5.3-flash}}        & \ch{31--34} & \ch{66.0--70.8\%} & \ch{0.213--0.233}   & \ch{18--22} \\
\ch{\texttt{qwen4-35b-a3b}}        & \ch{36--40} & \ch{64.9--69.0\%} & \ch{0.242--0.264}   & \ch{19--23} \\
\ch{\texttt{deepseek-v4.1-flash}}  & \ch{32--33} & \ch{69.6--71.7\%} & \ch{0.220--0.227}   & \ch{22--23} \\
\bottomrule
\end{tabular}
\end{table}

\FloatBarrier
\subsection{RQ5: Where the FPs Come From}\label{sec:taxonomy}
\ch{This subsection answers RQ5 by establishing whether the FP load follows from the recall-first objective or from identifiable failure modes in individual rules.}

A static audit of all 1{,}833 rules in version 0.3.0 of the recall-first ruleset identified 7 failure-mode classes, labelled D1 to D7 (D for defect; Table~\ref{tab:taxonomy}). These are pattern bugs, not recall/precision
trade-offs, and the distinction is the central empirical claim of this study.
Section~\ref{sec:ablation} reports class D3 recurring in the \texttt{-audit} tier
added after this audit, which is evidence that identifying a failure mode does
not by itself prevent its reintroduction.

\begin{table*}[!h]
\caption{Rule failure-mode taxonomy and dataset impact.}
\label{tab:taxonomy}
\centering
\small
\begin{tabular}{@{}c p{0.40\textwidth} p{0.22\textwidth} p{0.28\textwidth}@{}}
\toprule
& Defect & Scope & Dataset impact \\
\midrule
D1 & Sink receiver is an unbound metavariable
   & 305 rules & \textbf{53\% of all findings} \\
D2 & A \texttt{pattern-sources} entry that the rule's own \texttt{pattern-sinks} also matches
   & 7 rules & 345 findings \\
D3 & Framework in the namespace, no framework requirement in the logic
   & 1{,}453 rules (79\%) & 576 certain FPs \\
D4 & Sanitizers named in the message, absent from the logic
   & 292 rules; 145 self-defeating & fires after its own advice is applied \\
D5 & No production / non-production distinction
   & all 1{,}833 rules & 288 findings \\
D6 & Attribute rules that do not constrain the element
   & JavaScript XML (JSX) / template rules & 74 findings \\
D7 & \texttt{severity} / \texttt{confidence} anti-correlated with measured precision
   & ruleset-wide & HIGH $\rightarrow$ 0.0\%, WARNING $\rightarrow$ 8.4\% \\
\bottomrule
\end{tabular}
\end{table*}

D1 and D2 are the largest contributors. In the first, nothing constrains
\verb|$CLIENT| to a Hypertext Transfer Protocol (HTTP) client, so \texttt{dict.get()}, \texttt{session.get()},
and \texttt{os.environ.get()} all match as outbound HTTP calls. In the second, the
source pattern also satisfies the sink pattern, so a single
\texttt{os.environ.get()} is both ends of the ``flow''. The target library does
not appear anywhere in the dataset. Listing~\ref{lst:d1d2} illustrates both failure modes through 2
representative rule patterns that collectively generated 663 FPs.

\begin{lstlisting}[language=,caption={Examples of D1 and D2 generating 663 false positives and no true positives.},label={lst:d1d2}]
# python/fastapi/ssrf-outbound-request -- 383 findings, 0 real
- pattern: $CLIENT.$METH($URL, ...)   # $CLIENT unbound
  metavariable-regex:
    metavariable: $METH
    regex: ^(get|post|put|delete|...)$

# python/paramiko/sftp-path-traversal-taint -- 280 findings, 0 real
pattern-sources:  os.environ.get(...)
pattern-sinks:    $SFTP.get($X, ...)   # the source IS the sink
\end{lstlisting}

D7 deserves particular attention because it shows that the confidence and severity labels assigned by rule authors do not necessarily reflect how accurately the rules perform on real-world code. On this dataset, the higher labels were associated with lower measured precision, not higher. Rules marked \texttt{confidence} HIGH achieved 0.0\% precision. The same result was observed for rules marked \texttt{severity} ERROR, which also achieved 0.0\%, compared with 8.4\% for WARNING rules. Author
judgement of rule quality, unvalidated against real code, carried negative
information. Any triage scheme ordering by author-assigned severity would have
ranked the worst rules first. \ch{The number of findings behind each share is not recorded in the released material, so these figures show the direction of the relationship rather than its size, and the labels have not been recalibrated since this measurement.}

\subsubsection{Remediation and Its Cost}
Before any fix was applied to the full ruleset, 4 prototype fixes were tested on individual rules. The aim was to check whether each fix could reduce FPs without losing genuine detections (Table~\ref{tab:remediation}). Each prototype addressed one or more of the failure modes in Table~\ref{tab:taxonomy}. For example, one limited an unbound sink receiver to the library targeted by the rule (D1), while another distinguished production code from non-production code (D5). After testing, fixes for the D1, D3 and D4 failure modes were applied across the ruleset, as described below.

The result changes how the architecture's premise should be interpreted. The FPs were removable at no measurable recall cost. Rather than being
an inherent cost of recall-first tuning, these FPs resulted from failure
modes that the recall-first approach made easier to tolerate and harder
to notice.

\begin{table}[!h]
\caption{Prototype remediation.}
\label{tab:remediation}
\centering
\footnotesize
\setlength{\tabcolsep}{4pt}
\begin{tabular}{@{}llrrl@{}}
\toprule
Rule & Defect & Before & After & Fixture \\
\midrule
\makecell[l]{\texttt{fastapi.}\\\texttt{ssrf-outbound-request}} & D1    & 383 & \textbf{1}  & passes \\
\makecell[l]{\texttt{paramiko.}\\\texttt{sftp-path-traversal}}  & D1+D2 & 280 & \textbf{0}  & passes \\
\makecell[l]{\texttt{react.}\\\texttt{javascript-url-href}}     & D6    &  74 & \textbf{21} & passes \\
The 2 PRNG rules                                                 & D5    & 234 & \textbf{6}  & n/a \\
\midrule
\textbf{Total} & & \textbf{971} & \textbf{28} & \\
\bottomrule
\end{tabular}
\end{table}

Remaining work was carried out at scale (D1 across 45 rules, D3 across 531, D4 across 33), each change verified against the rule's own fixture. Two lessons can be drawn from this process.

\begin{enumerate}
\item \textbf{A passing fixture is necessary but not sufficient.} Several rules were narrowed in ways that passed the test harness yet lost real detection shapes, including an Express handler behind middleware, a jQuery traversal chain, and an HTTP client held on \texttt{self}. Catching over-narrowing requires a positive-control dataset of known-vulnerable shapes per rule class, alongside the negative control that catches over-firing.

\item \textbf{Gating on a framework is wrong when the vulnerability is not framework-specific.} Gating \texttt{jwt-in-localstorage} on React/Vue/Angular removed 39 of 41 findings, including confirmed TPs. However, storing a token in \texttt{localStorage} is a browser-storage vulnerability with no library involved. That change was therefore reverted.
\end{enumerate}

Applying the full remediation reduced raw volume from 2{,}167 to 845 findings
while retaining all confirmed issues.  A post-remediation
precision figure is deliberately not quoted because the remediated
bundle has not been re-adjudicated from scratch, and computing precision
against the prior adjudication would reuse labels that informed the
fixes. Re-adjudication on a
fresh repository set is reported as future work (Section~\ref{sec:future}).
\subsubsection{What the Precision Audit Changed, and Where It Did Not}\label{sec:audit}
An audit undertaken to remove the FP load succeeded in-sample and produced no measurable benefit out-of-sample.

\ch{Six read-only auditors examined all 2,070 rules against the evidence of the 2 development datasets and reported 35 systemic failure-mode classes. The most common failure mode was a recurrence of D3, described in
Section~\ref{sec:taxonomy}, in the low-confidence tier added after the
initial audit. This occurred because the generator for the low-confidence
tier replaced a rule's source with any parameter of the enclosing
function and copied the sinks unchanged. Because the source had been the rule's only tie to its framework, and
because most sinks accept any receiver, a rule named for one web framework
matched a regular-expression call, and a rule named for a database library matched
a list transformation. In total, 72 such rules produced 4{,}108 of the 4{,}962
findings raised on the production repositories, none of which use those
frameworks.}

The remediation involved editing 535 individually written rules and rebuilding the automatically generated low-confidence tier. After this change, each rebuilt rule fires only in files where there is clear evidence that the target framework is being used, such as an import of that framework. Every change was measured against the unaudited rule on both development datasets, reviewed by a second agent instructed to write vulnerable code the new
rule would miss, and pinned with a positive and a negative test case.

\ch{The impact of the precision audit across the 3 datasets is
summarised in Table~\ref{tab:auditgain}. On the dataset the audit was
tuned against, the low-noise edition improved precision by 9.1 points and \mbox{$F_1$} by 0.046. On
production code, \ch{measured on a November 2026 snapshot of the same repositories scanned with version 0.4.1 rather than on the version 0.4.0 census,} it removed 93\% of findings while retaining the same 18 of
40 issues confirmed after re-adjudication (Section~\ref{sec:threats}). However, on the held-out sample, the audit produced
no measurable improvement, with 72 detections compared to 75,
44 findings at fixed sites compared to 50, and a marginal reduction
in \mbox{$F_1$}.}

\ch{The results indicate that the precision gain was due to in-sample
tuning. The audit remains justified on operational grounds, since
a 93\% reduction in alert volume at unchanged coverage is valuable
irrespective of whether it generalises, and the low-noise edition is the one that would be deployed without a verifier. However, the claim that the audit improves
precision on real vulnerabilities is not supported and is withdrawn. This is the clearest evidence in this study for the general proposition of
Section~\ref{sec:transfer} that a change validated only on the dataset that motivated
it should not be reported as an improvement.}

\ch{Two losses in detection were recorded and are reported explicitly.
One vulnerability previously credited to the low-confidence tier in
Section~\ref{sec:cve} is no longer detected. A genuine finding was also
lost on production code, involving a path traversal vulnerability that
had been reported only by rules for frameworks the affected file does
not use. In addition, the audit's central gate could not be adequately tested,
as the production repositories contain almost no code in the gated
frameworks. Therefore, the noise reduction demonstrates that the rules
avoid matching unrelated code but provides no evidence of their
behaviour in genuine applications of those frameworks.}

\begin{table}[!h]
\caption{Effect of the precision audit, in-sample and out-of-sample.}
\label{tab:auditgain}
\centering
\renewcommand{\arraystretch}{1.35}
\setlength{\tabcolsep}{4pt}
\begin{tabular}{@{}llrrr@{}}
\toprule
Dataset & Measure & \makecell[r]{Before\\audit} & \makecell[r]{After\\audit} & Change \\
\midrule
\multirow{2}{*}{\makecell[l]{Development\\{\footnotesize in-sample}}}
  & Precision & 65.1\% & 74.2\% & $+9.1$ pt \\
  & $F_1$     & 0.510  & 0.556  & $+0.046$ \\
\midrule
\multirow{2}{*}{\makecell[l]{Held-out\\{\footnotesize out-of-sample}}}
  & Precision & 60.0\% & 62.1\% & $+2.1$ pt \\
  & $F_1$     & 0.416  & 0.409  & $-0.007$ \\
\midrule
\makecell[l]{Production\\{\footnotesize in-sample, Nov 2026}}
  & Findings  & 12{,}491 & 897 & $-93\%$ \\
\bottomrule
\end{tabular}
\end{table}
\FloatBarrier

\FloatBarrier
\subsection{RQ6: Why the Quality Gates Passed}\label{sec:gates}
\ch{This subsection answers RQ6 by examining why the ruleset's own quality gates did not surface the failure modes of RQ5.}

This is the finding with the broadest practical relevance. The recall-first ruleset has a contract linter, a paired
fixture for every rule, a coverage-gap harness, and a noise benchmark.
Despite passing all these
quality checks, 53\% of the ruleset's output on real code was attributable
to a single failure-mode class.

\subsubsection{Fixtures Prove the Wrong Property}
\texttt{paramiko.sftp-path-traversal-taint} passes the engine's test harness while
firing 280 times on a dataset containing no paramiko. A paired fixture verifies that the rule detects a vulnerable code
example and does not flag a similar but non-vulnerable example.
However, it does not verify that the rule avoids generating findings
on unrelated code. Each fixture is written by the rule's author
based on the same assumptions and code patterns used to develop
the rule, so it may inherit the rule's blind spots. The missing
quality gate is a negative-control dataset consisting of independently
authored code on which the rule is expected to produce no findings.

\subsubsection{Unrepresentative Dataset in the Noise Benchmark}
The noise gate flags a rule as excessively noisy when its finding density, measured in findings per thousand lines of code (KLOC), is at or above both the 90th percentile (P90) of the densities of all rules in the same language and a fixed floor of 1.0 findings/KLOC. No rule was flagged. For Python, the P90 of rule densities in that run was only 0.116 findings/KLOC, so the fixed floor of 1.0 was the threshold that decided whether a rule was flagged. On the production dataset, \texttt{fastapi.ssrf-outbound-request}
generated 2.69 findings/KLOC and \texttt{paramiko.sftp-path-traversal-taint}
generated 1.96 findings/KLOC, meaning that both would have exceeded
the noise threshold. The threshold itself was appropriate, but the
dataset consisted of framework and library source code, which did
not contain the code patterns that these rules incorrectly matched.
This demonstrates that library source code alone is not representative
of the code customers scan.

\subsubsection{Continuous Integration Covers One Engine Only}
Six rules for Solidity, the language of Ethereum smart contracts (per-language rule counts in Table~\ref{tab:langs}), fail to load under upstream Semgrep 1.173.0 despite passing under OpenGrep, so the 1{,}833/1{,}833 pass rate of the version 0.3.0 test suite is engine-specific. This limitation does not affect the results of this study because none of the scored cases contains Solidity code. The production repositories contain no Solidity files, the only Solidity entry in the advisory dataset is excluded because it cannot be detected by SAST, and the held-out sample contains no Solidity cases.
However, this limits the portability of the ruleset to other engines. The production engine has a gap of its own. In version 0.4.1, 29 rules (19 Java and 10 Kotlin) pass the lint checks but do not load on \texttt{opengrep} 1.25.0, which skips them without an error in its default non-strict mode, so they contributed no findings to the version 0.4.1 results on that engine. The rules repository now lists these rules, and continuous integration fails on any new rule that does not load.

\FloatBarrier
\subsection{Ruleset Composition, and Its Weak Relation to Detection}
\label{sec:inventory}
The 2 preceding studies measure what each ruleset finds. This subsection
examines what each ruleset contains, because the 2 are related more loosely
than is usually assumed, and their comparison can otherwise be misinterpreted. The analysis focuses solely on ruleset composition
without scanning any code, so the figures reported do not represent
recall or precision. Table~\ref{tab:inventory} compares the composition of the 2 rulesets
in terms of rule types, language and weakness coverage, and metadata.

\begin{table}[!h]
\caption{Ruleset composition. The community column is the public Registry (\texttt{r/all})~\cite{semgrepregistry}.}
\label{tab:inventory}
\centering
\footnotesize
\setlength{\tabcolsep}{4pt}
\begin{tabular}{@{}lrr@{}}
\toprule
Metric & \makecell[r]{Recall-first\\ruleset} & \makecell[r]{Community\\registry} \\
\midrule
Executable rules            & 2{,}070 & \textbf{3{,}205} \\
Security rules              & 2{,}070 & \textbf{2{,}390} \\
Taint rules                 & \textbf{1{,}117 (54.0\%)} & 346 (14.5\%) \\
Search rules                & 953 & \textbf{2{,}044} \\
Language targets            & 15 & \textbf{29} \\
Distinct CWEs               & 223 & \textbf{241} \\
With CWE tag                & \textbf{100\%} & 100\% \\
With OWASP tag              & \textbf{100\%} & 80.4\% \\
With confidence tag         & \textbf{100\%} & 79.0\% \\
\bottomrule
\end{tabular}
\end{table}

The relative size of the 2 rulesets depends on which collection
of Semgrep rules is included in the comparison. Against the live
Registry, the baseline holds 320 more security rules, but against the official
repository alone (which is what Sections~\ref{sec:prod} and \ref{sec:cve} actually ran), the recall-first ruleset holds 367 more. The difference is third-party community
rules, none of which took part in either study. The Registry is reported because it is the harder comparison for the recall-first ruleset.

The structural difference lies in rule type rather than size.
Taint rules that follow data from a source to a sink account for
54.0\% of the recall-first ruleset against 14.5\% of the Registry's
security rules, with $3.2\times$ as many such rules in absolute terms. The baseline is correspondingly broader in surface, covering 14 targets that the recall-first ruleset does not scan at all, including Terraform (266 rules), regex rules, mostly for secret detection (240), generic text, YAML, Dockerfile, and others. This is the same coverage gap Section~\ref{sec:prod} measures from the other direction as 24 infrastructure issues of which the recall-first ruleset detects none.

\subsubsection{Weak Correspondence Between Rule Counts and Detection}
Comparing the per-class rule counts with the per-class CVE detections
of Section~\ref{sec:cve} reveals a relationship that holds in 3 classes
and fails in 5. Where the recall-first ruleset contains 2 to 3 times the
number of rules (SQL injection, SSRF, and path traversal), it also
detects more CVEs in those classes. Elsewhere, rule counts provide
little indication of detection performance. With $17\times$ the
template-injection rules and $2.5\times$ the prototype-pollution
rules, the recall-first ruleset detects fewer CVEs in both classes.
XXE rule counts are nearly equal (60 against 56), while detections
are 9 against 1. Despite the Registry's 276 rules tagged CWE-798 (hard-coded credentials)
and the recall-first ruleset's 48, neither ruleset detects any of the
6 hard-coded-secret CVEs.

The relevant conclusion is methodological rather than competitive.
Rule counts indicate the intended scope of a ruleset rather than
its actual detection coverage. One rule may cover many sources,
sinks, and frameworks, while another covers a single call.
Furthermore, framework variants, audit companions, and per-language
copies increase rule counts without a corresponding increase in
recall. The number of taint rules does not indicate how complete
their sources, sinks, and sanitisers are. Section~\ref{sec:ablation}
documents 11 of 25 cases in which a taint rule did not recognise
the sanitiser added by the maintainer. Ruleset comparisons conducted
by counting rules or covered CWEs therefore measure intended scope
and should not be reported as actual detection coverage.

\FloatBarrier
\section{Discussion}\label{sec:discussion}
\rev{This section interprets the evaluation in relation to the 6 research
questions. It first identifies what the results establish about detection
and verification, then considers the practical implications and the
boundaries imposed by the evaluated rules and available program context.}

\subsection{What the Evidence Supports}
\rev{The results support the detection component of the proposed approach
more strongly than its precision-recovery component. On production
application code, the recall-first ruleset detects 18 of 20 confirmed issues, compared with 6 for the community baseline ($p = 0.0042$). On the advisory
dataset, it detects 37.9\% of the 319 eligible vulnerabilities, compared
with 22.9\% for the baseline ($p \approx 6 \times 10^{-8}$), and this
advantage is maintained under the same-engine control. These results address RQ1, while the
vulnerable-versus-fixed comparison in RQ2 provides a separate test of
whether findings correspond to the vulnerability rather than merely to
the surrounding code pattern.}

\rev{The held-out evaluation provides the relevant test of generalisation.
On the sample drawn after the rules were frozen, the recall-first ruleset detects 75
vulnerabilities, compared with 42 for the community baseline and 22 for
the second baseline. The absolute detection level is lower than on the
development dataset, but the relative advantage over the community
baseline is retained. The evidence therefore supports the transfer of the relative detection advantage under the conditions evaluated but does not establish comprehensive coverage of real-world vulnerabilities.}

\ch{The comparison with the community baseline is between 2 rulesets that differ in more than their tuning objective. They have different authors and inventories and a different mix of rule types (Section~\ref{sec:inventory}), and the baseline's precision-first tuning is assumed from the pressures described in Section~\ref{sec:related} rather than measured here. The detection advantage therefore belongs to the recall-first ruleset as built, not to recall-first tuning in isolation. Two contrasts within the ruleset separate its parts on the held-out sample. Removing the deliberately broad audit tier lowers detections from 75 to 59 at unchanged site-level precision, so this tier supplies about half of the lead over the baseline, and the remaining rules supply the other half (59 against 42). The low-noise edition comes from the precision audit, which fixed rule bugs and rebuilt the tier so that it fires only where the file uses the target framework. It detects 72 vulnerabilities against 75 while raising 93\% fewer findings on production code, so the broad tier pays for itself, but making it broader still adds noise rather than detections.}

\rev{The evidence for the verifier is more limited. A production census
measures 96.3\% of FPs cleared at 92.5\% retention, showing
that the verifier can substantially reduce the number of findings in that
setting. However, when evaluated against fixing-commit evidence, no tested
configuration of either model improves $F_1$ over disabling the verifier.
The 2 measurements answer different questions: clearance describes how
many findings the verifier removes, whereas the fixing-commit evaluation
tests whether those decisions improve the balance between retained
vulnerabilities and FPs. The former should not be interpreted
as proof of the latter.}

\rev{This distinction also clarifies what the verifier appears to do well.
It can assess whether a finding is defensible from the evidence available
in the supplied context. That task is not necessarily equivalent to
determining whether the underlying code contains a vulnerability,
particularly when the relevant caller or dataflow relationship is outside
the available context. The results thus qualify the original premise that
a second-stage verifier can recover the precision cost of broad detection
without a corresponding loss of genuine vulnerabilities.}

\rev{Finally, the FP analysis does not support treating all
rule-level noise as an unavoidable cost of recall-first tuning. The
taxonomy and remediation results identify failure modes that can be
addressed at the rule or quality-assurance level. The appropriate
distinction is between FPs that arise from deliberately broad coverage and those caused by unintended rule behaviour. Addressing the latter provides an opportunity to reduce noise without compromising the recall-first objective.}

\subsection{Comparison with Published Detection Rates}\label{sec:litcompare}
\ch{A recall figure is meaningful only beside the criterion that produced it, and
published figures for this task span a wide range. This subsection places the
held-out result among them and states where other work reports higher numbers.}

\ch{Table~\ref{tab:lit} compares the detection rate obtained on the
held-out sample with those reported in previous studies. Two observations
follow from this comparison.}

\begin{enumerate}
    \item \ch{\textbf{Higher recall than that of this study is
    reported elsewhere.} A neurosymbolic system combining an
    over-approximating taint specification with a language model detected
    45.8\% of 120 Java vulnerabilities, compared to 22.5\%
    detected by a commercial engine~\cite{li2025iris}. This corresponds
    to a detection ratio of 2.04, compared to the ratio of 1.86 obtained
    in this study. A longitudinal study of C and C++ analyzers
    reported a recall of 46.5\% for a configured version of
    Semgrep~\cite{fixeddetectors2026}. No higher detection rate than
    either is claimed.}

    \item \ch{\textbf{The criteria differ more than the rates.} The
    C/C++ study counts a case as detected when any finding falls
    anywhere in a changed file. The same study reported an area under
    the receiver operating characteristic between 0.495 and 0.526,
    indicating that the analyzers barely distinguished vulnerable
    from fixed code, and noted that many positives were unrelated to
    the labelled repair. Under the criterion used in this study,
    such findings are not credited, and the discrimination measure of
    Section~\ref{sec:cve} excludes them explicitly. The Java study
    evaluated 120 cases in a single language, selected for a curated
    benchmark, and reported an average false-discovery rate of
    84.8\%, implying a precision of approximately 15\%
    compared to the 60\% measured in this study at the
    annotated site. Consequently, recall and precision move in opposite
    directions across these studies, and neither metric alone
    characterises a tool.}
\end{enumerate}

\ch{A single figure in the literature is consistent with this result. A benchmark of rule-based and language-model scanners, written by authors at a scanner vendor, places Semgrep at 17.5\% recall on hand-labelled vulnerable applications~\cite{realvuln2026}, against the 17.1\% measured for the same baseline here on a different dataset and a different criterion. That agreement supports the baseline figure, and therefore the ratio this study reports. The same study places general-purpose language models between 26\% and 50\% recall at precision above 0.70, which is a higher operating point than any ruleset evaluated here. Its dataset, however, consists of intentionally vulnerable teaching and competition applications rather than maintainer-fixed vulnerabilities.}

\begin{table}[!h]
\caption{Published detection rates on real vulnerabilities, under differing criteria.}
\label{tab:lit}
\centering
\footnotesize
\begin{tabular}{p{0.26\columnwidth}rrp{0.30\columnwidth}}
\toprule
\ch{Study} & \ch{\mbox{$n$}} & \ch{Recall} & \ch{Detection criterion} \\
\midrule
\ch{Semgrep, C/C++~\cite{fixeddetectors2026}} & \ch{20{,}000} & \ch{46.5\%} & \ch{any finding in a changed file} \\
\ch{IRIS, Java~\cite{li2025iris}}             & \ch{120}      & \ch{45.8\%} & \ch{curated benchmark, 1 CVE per project} \\
\ch{This study, 15 languages}                  & \ch{252}      & \ch{31.8\%} & \ch{right-family finding within 3 lines of the annotated site} \\
\ch{CodeQL, Java~\cite{li2025iris}}           & \ch{120}      & \ch{22.5\%} & \ch{as IRIS} \\
\ch{CodeQL, C/C++~\cite{fixeddetectors2026}}  & \ch{20{,}000} & \ch{20.7\%} & \ch{any finding in a changed file} \\
\ch{Baseline, this study}                      & \ch{252}      & \ch{17.1\%} & \ch{as this study} \\
\ch{Semgrep~\cite{realvuln2026}}              & \ch{676}      & \ch{17.5\%} & \ch{hand-labelled sites, vulnerable apps} \\
\bottomrule
\end{tabular}
\end{table}

\ch{This comparison offers methodological insights rather than competitive ones.
Detection
rates in the literature cannot be directly compared across studies
unless the localisation criterion, dataset construction, and precision
operating point are also reported. This study reports a lower rate
than 2 published systems under criteria that are, respectively, looser in
localisation and narrower in language coverage, and a higher rate than every
rule-based baseline measured under its own criterion.}
\subsection{The Case for Adoption}
\rev{The strongest adoption case is the measured detection advantage,
considered together with its qualifications. On production
application code, the ruleset identified 3 times as many confirmed
issues as the community baseline (18 against 6 out of 20, $p = 0.0042$).
This advantage was also observed across the 319 eligible advisories,
where the ruleset achieved a detection rate 15 percentage points higher
than the baseline (37.9\% against 22.9\%, $p \approx 6 \times 10^{-8}$). The same-engine control supports the
interpretation that this difference is not explained solely by the
analysis engine. The held-out sample further shows that the relative
advantage is present beyond the repositories and vulnerabilities
consulted during rule development.}

\rev{These results should not be read as evidence that the ruleset detects
most real vulnerabilities. The advisory evaluation shows substantial
missed coverage, and the discrimination measure is lower than the
detection measure. In particular, 3 in 5 eligible vulnerabilities are missed by detection and 4 in 5 by discrimination, with misses
concentrated in path traversal and XSS. The practical claim is therefore
comparative, as the recall-first ruleset detects more than the baselines on
these datasets, while both rulesets retain important coverage limitations.}

\rev{The licensing characteristics are a separate practical consideration.
The original rules are released under the MIT licence,
which may make it suitable for organisations whose deployment choices are
constrained by the licensing of alternative rule collections. However,
this availability does not itself establish detection quality, as that
claim rests on the empirical comparisons above.}

\rev{The infrastructure results should likewise be interpreted as a
composition result rather than as a capability of the recall-first ruleset. The ruleset does not provide the infrastructure rules described in the
evaluation, and the composed stack instead relies on Checkov for this
coverage. Checkov is an
off-the-shelf third-party component, not a contribution of this study.
Accordingly, the application-code results describe the recall-first ruleset, while the
infrastructure and composed-stack results describe the evaluated
combination. The composed stack's 79.5\% result against 54.5\% for the
baseline is a consistent lead, but it does not reach the stated
significance threshold ($p = 0.061$) on the 44-issue pool.}

\subsection{Implications for Practitioners}
\rev{The findings suggest 5 practical considerations.}

\begin{enumerate}
    \item \rev{No single ruleset should be assumed to cover the full set
    of relevant weaknesses. The 2 rulesets agree on only 4 of the 44
    confirmed issues, while 64 advisory entries are detected by the
    recall-first ruleset alone and 16 by the baseline alone. Evaluating
    complementary tools as a stack may therefore reveal coverage that
    neither provides independently. The evaluated combination pairs
    application-code rules with a dedicated infrastructure-as-code scanner.}

    \item \rev{Per-rule precision should be measured on representative
    code rather than inferred from author-assigned metadata.}

    \item \rev{Negative-control examples should be included in quality
    gates so that tests assess not only whether a rule detects its
    intended vulnerable example, but also whether it avoids unrelated
    code.}

    \item \rev{Ruleset selection should not rely on rule counts or
    declared CWE coverage alone, as these describe the intended scope
    of a ruleset but do not necessarily predict its detection performance.}

    \item \ch{The output should match its consumer. Even with the verifier, about 1 in 3 findings is genuine at finding level (Table~\ref{tab:finding}, modelled), which suits an application-security triage queue better than comments on a developer's pull request. The share of findings that developers act on should be measured before such a deployment.}
    
\end{enumerate}

\subsection{Design Boundaries}
\rev{The two-stage architecture has practical boundaries. The verifier
must have a low per-finding processing cost, as verification costs may
dominate if the number of raw findings approaches the size of the
code base. The design also assumes that, in the target setting,
missing a vulnerability is more costly than reviewing an additional
finding. Finally, the architecture depends on FPs being
filtered before they reach developers. Without an effective verification
or triage stage, a recall-first ruleset could reproduce the alert burden
that motivates precision-oriented rule design.}

\ch{Sending code to a third-party model provider also requires a data-governance decision by the organisation that runs the scanner, and the verifier adds an attack surface of its own (Section~\ref{sec:future}).}

\subsection{One Ceiling, Reached Twice}
\rev{The production-dataset recall measure is relative because its
denominator is formed from issues identified by at least one evaluated
tool. A vulnerability missed by every tool is therefore not represented
in that denominator. The advisory dataset addresses this particular
limitation by defining its eligible entries independently of the
evaluated tools. It also reveals a structural limit shared by the
detection and verification stages.}

\rev{Both rulesets use intrafile taint tracking, so a source in one file
that reaches a sink in another may remain undetected even when the
source and sink inventories are otherwise complete. The audit of the
rules' CVE misses attributes 44\% to this category. The verifier
encounters a related limitation when a library sink is visible but the
caller that establishes whether the input is attacker-controlled is
outside the available context. The 2 stages therefore encounter
different manifestations of a missing cross-file relationship.}

\rev{The results suggest that additional program context, such as a
caller-side entry-point index or cross-file taint analysis, could address
part of this shared limitation. A wider context window or a different
prompt is not necessarily sufficient when the required relationship is
not represented in the supplied evidence. Targeted instructions against
the 4 observed verifier failure causes improved $F_1$ by 3.0 points,
but did not close the gap. The recall-first claim should consequently
be understood within the class of flows the rule language can express,
not as a claim of coverage across the full vulnerability space.}

\section{Threats to Validity}\label{sec:threats}
\ch{This section states the threats to validity in the 4 standard categories.
It serves the objective by bounding what the measurements in
Section~\ref{sec:eval} may be taken to establish.}

\subsection{Construct Validity}
\subsubsection{\ch{Two Pre-Registered Tiers Were Not Executed}}
\ch{The protocol specified 3 held-out tiers. Only the first was run, and the 2 that were not bear directly on the audit of Section~\ref{sec:audit}.}

\ch{The second tier would have measured finding density and sampled precision on
open-source applications carrying no known vulnerability, selected by a fixed
rule. Without it, the only noise measurement in this study is on the authors'
own repositories, which the rules were tuned against. The third tier would have
scanned real applications built on the frameworks the audited tier targets.
While Section~\ref{sec:audit}
reports the audit removing findings from code that does not use those
frameworks, the third tier was designed to test the other half of that
claim, namely that the gated rules still fire where the framework is
present. This aspect remains untested. The production repositories contain
almost no code in the gated frameworks, so they cannot substitute for it, and it therefore cannot be excluded that the gate suppresses genuine findings in
framework-using code. Both tiers are specified in the released protocol and
remain to be run.}

\ch{The pre-registration has limits of its own. The protocol, seed and frozen commit live in the authors' repository rather than an external registry, although the frozen commit was pushed to GitHub on the day it was made. The development history that records this is not published, so readers cannot check these dates. The second labelling pass was added on 22 November, after the first pass and before any scan. The held-out split is by repository, not by time, so many held-out advisories were already public while the rules were written, and indirect exposure through public sources cannot be excluded.}

\subsubsection{\ch{Provenance of the Held-Out Labels}}
\ch{The held-out sample of Section~\ref{sec:heldout} removes the contamination
threat that governed earlier versions of this study, and introduces a different
one in its place. The vulnerabilities themselves are real and their fixes are
the maintainers' own. Three labels that determine the score, however, were
produced by a model rather than by a human expert:}

\begin{enumerate}
\item \ch{\textbf{Eligibility.} Whether a vulnerability is of a kind that a pattern or
single-file analysis could detect in principle. This decision removed 319 of 608
usable candidates and therefore sets the denominator of every recall figure.}
\item \ch{\textbf{The annotated site.} Which line is the vulnerable line. Detection
is scored within 3 lines of it, so a displaced site changes both detection
and discrimination.}
\item \ch{\textbf{The weakness family.} Whether a finding is of the right family to
be credited. Section~\ref{sec:heldout-gitlab} shows this judgment costing one baseline about 4 detections.}
\end{enumerate}

\ch{Each label was produced twice, independently, under a single written rubric, with
agreement on 795 of 843 decisions (\mbox{$\kappa = 0.91$}). \ch{Both labels of each case came from the same model (\texttt{claude-mythos-5-2} for 823 candidates and \texttt{claude-fable-5-2} for 20)} and the same rubric, so the
figure measures the reproducibility of the rubric, not the correctness of the
labels, as even a systematically mistaken rubric could produce
an agreement score close to 1. The 37 cases on
which the passes disagreed were excluded rather than resolved, and if those
cases are systematically the harder ones, their removal biases the sample in an
unmeasured direction. No human expert has verified any held-out label.
This
limitation is addressed in Section~\ref{sec:future}, which proposes
human verification of a stratified random subset and adjudication of
the 37 disagreements.}

\ch{The production dataset carries the opposite profile. Its labels were established by human adjudication, and an independent blind re-adjudication agreed on 91.3\% of items (\mbox{$\kappa = 0.82$}), overturning 5 and adding 1 for a revised total of 40 confirmed vulnerabilities. Its denominator, however, is pooled from tool output, so a vulnerability that no tool flagged cannot enter it. Neither dataset is sound in both respects, and this study does not pool them.}

\subsubsection{Pairing of Datasets with Ruleset Versions}
\ch{Several versions of the ruleset are evaluated in this study. It is important to distinguish between them because the evaluations do not all use the same version.

Section~\ref{sec:prod} evaluates versions 0.2.1 and 0.3.0, while the verifier census in Section~\ref{sec:rq4} uses version 0.4.0. The CVE evaluation in Section~\ref{sec:cve} uses version 0.4.1. The held-out evaluation (Section~\ref{sec:heldout}) and its verifier experiments (Section~\ref{sec:heldoutverifier}) use 2 editions, version 0.4.1 and version 0.4.1 low-noise.

The CVE verifier experiment in Section~\ref{sec:verifier-cve} uses version 0.4.0 with scorer v1. These results have not been rescored under scorer v2. Similarly, the production-code evaluation has not been repeated using version 0.4.1.

This distinction matters when interpreting the headline application-code result. The recall-first ruleset detects 18 of the 20 confirmed application-code issues (90\%), compared with 6 (30\%) for the community baseline (Table~\ref{tab:surface}). However, this result is based on version 0.2.1, which is 2 minor versions behind the version used in the CVE evaluation.}

\subsubsection{Ground Truth and Adjudication Procedure}
Ground truth on the production dataset is based on expert judgment of
exploitability given the available context, although raters lacked full
runtime and deployment context for some findings. The adjudication is
LLM-assisted rather than fully manual, and this is the principal
construct-validity threat to the production results. Human
effort was
directed at findings a model had already assessed, not at the source
independently, so a real vulnerability the model dismissed and the reviewer did
not revisit would be absent from the ground truth, inflating every reported
recall figure by an unmeasured amount, on top of the pooled-recall upper bound
noted below. The literature gives specific grounds for caution, as models
have been observed declaring escaped input safe and concluding that real
sinks were adequately sanitized~\cite{ni2026llmvdjs}, which is precisely
the failure mode that would silently remove issues from the denominator. Two factors limit this concern without eliminating it. The adjudicating
model had whole-repository access, so it was better informed than the
pipeline verifier it was used to evaluate, and its determinations were
reviewed against the source code rather than accepted without review. Fully independent human annotation of a stratified subsample, with
inter-rater agreement reported, would help assess the reliability of
the ground truth and is proposed as a priority for future work. 

For DSVW and NodeGoat, reduction of each catalogue to SAST-observable sinks excludes Document Object Model (DOM)-based XSS, cross-site request forgery (CSRF), and clickjacking, meaning that a different reduction
would shift the denominators. Accuracy calculated over the pooled set
of candidate findings is dominated by noise volume, as TNs represent
non-vulnerable sites flagged by other configurations but not by the
configuration being evaluated. Accuracy should therefore not be used
to rank configurations.

\subsection{Internal Validity}
The DKB discipline (no sink added because it raised a benchmark score) is
reported as a documented process assumption that cannot be externally
verified. Precision is estimated through stratified sampling and
censuses rather than exhaustive enumeration.
Verdicts are persisted by fingerprint and reused across scans, and an organisation
memory incorporates prior verdicts into later prompts. Consequently, the
deployed verifier's behaviour depends on previous scans and verdicts,
unlike the verifier in the controlled evaluation. The engine does not
produce fully reproducible results, as repeated scans of the largest
repository under identical settings differed by 1 finding in
approximately 980. Following Kang \emph{et
al.}~\cite{kang2022detecting}, per-rule precision measured on this dataset must be
validated out-of-sample before use as a suppression threshold; this has not been done.

\ch{Language models took part in checking the ruleset and labelling the data, not only in verification. The 30 rules of the reviewed pack were reviewed only by an AI agent (\texttt{Claude Opus 5.5}), with no independent human review, and the held-out labels were produced by AI agents running \texttt{claude-mythos-5-2} and, for 20 candidates, \texttt{claude-fable-5-2} (Section~\ref{sec:heldout}). These models were trained on public code and advisories, which may include held-out vulnerabilities, so their involvement is a route of indirect exposure that the split by repository cannot remove.}

\ch{The CVE figures were produced before the second scorer correction (Section~\ref{sec:scorer}). The parity check indicates that the corrected scorer would change them by at most 2 cases per ruleset.}

\ch{The development-dataset verifier results of Section~\ref{sec:verifier-cve} rest on a single run per model, and the 2 models were reached through different APIs with different sampling controls, so the 3.1-point and 0.14-point \mbox{$F_1$} costs should be read as 1 observation each rather than as estimates. Both of those runs used the research artifact's vendored prompt, which currently shows 6 drift failures when compared with the production verifier's prompt, so they describe the controlled evaluation of the research artifact rather than the deployed platform. On the held-out sample, each of 3 models was run 3 times with the production prompt, and the \mbox{$F_1$} of a single ruleset varied by up to 2.8 points between runs of the same model (Section~\ref{sec:heldoutverifier}).}

\subsubsection{Unresolved Internal Discrepancies}
Four numeric disagreements between the authors' own records remain unreconciled at the time of writing, and they are listed rather than silently selecting a value. The
production-dataset census is reported as 244 distinct sites in 1 record and 249 in 2 others. The \texttt{keep\_fp} transfer rate was estimated from $n{=}552$
in 1 record and $n{=}566$ in another. A figure attributing 44\% of misses to a
single reachability cause was at one point ascribed to the verifier's discarded
TPs when its source is an audit of the rules' misses. And the
modelled transfer rates of Table~\ref{tab:verifier} sum to 99.7\% rather than
100\%, with the remainder unexplained. Although none of these discrepancies changes the direction of the
reported results, all are documented for transparency.

\subsection{Statistical Conclusion Validity}
The McNemar tests treat CVEs as independent. It was verified that every discordant case arises in a distinct repository, which removes the most likely source of
clustering, but other forms of dependence between entries remain untested, such as shared upstream code, a common framework idiom, a vulnerability class fixed in a stereotyped way, or several detections coming from the same rule. Site-level precision on the CVE dataset does not represent a general
FPR, as an FP is defined as a finding from the correct weakness family
at the annotated site after the fix. Findings elsewhere in the fixed
file remain unadjudicated rather than being confirmed as false.
\ch{The production result is weaker than its p-value suggests. Of the 14 application-code issues found only by the recall-first ruleset, 8 are tokens written to browser local storage, flagged by 1 rule family across 4 repositories, and 4 are settings in a single Django file. Counted as 1 issue per pattern, the discordant pairs fall from 14 against 2 to 4 against 2 ($p = 0.69$). Several of these issues are configuration or hardening weaknesses rather than directly exploitable flaws.}

\subsection{External Validity}
Eleven repositories in 3 languages plus infrastructure cannot represent all 15 supported languages. The CVE dataset
admits only vulnerabilities whose fix can be pinned to a single changed line,
which favours surgically fixed classes over refactor-fixed ones and excludes well
over 100 candidate entries. Per-line-labelled
precision datasets do not exist for most non-Java languages, so precision outside
Java and PHP remains unmeasured. The comparison is limited to a single community baseline run from its official repository rather than the larger public  Registry, with no
evaluation of global-dataflow engines such as CodeQL, commercial tools, or agentic LLM scanners. The stack-level recall
margin does not reach significance and is reported as directional.

\section{\ch{Ethics}}\label{sec:ethics}
\ch{The production dataset consists of repositories owned by the authors'
organisation, scanned with the owner's authorisation; no third-party system was
scanned, and no vulnerability was exploited, triggered or validated by execution.
The advisory dataset contains only vulnerabilities that are already public and
already repaired by their maintainers, and this study reports detection outcomes
rather than exploitation techniques. No personal data was processed. Source
snippets transmitted to third-party model providers originated either from the
authors' own repositories or from public open-source projects, so no customer code
was included.}

\ch{Confirmed vulnerabilities in the production dataset were reported to the
owning teams through the organisation's internal remediation process before
publication, and no finding is described here in sufficient detail to locate an
unrepaired vulnerability in a named system.}

\subsection{\ch{Conflict of Interest}}
The ruleset and platform are developed and commercially operated by the authors'
organisation, and the raters are employed by that organisation. Mitigations: the
adjudication protocol and sampling criteria were fixed before data collection;
the advisory datasets, held-out labels and run records are published to permit independent re-scoring; the baseline
comparison is disclosed as being against a product the authors' system is intended
to replace; and results unfavourable to the system (per-finding precision
roughly half the baseline's, a fixed-site FPR roughly twice the
baseline's, a verifier that lowers $F_1$ on real CVEs under every model tested, a
version-over-version gain that disappears when a single low-confidence rule tier is
removed, a failure-mode taxonomy attributing the majority of the
noise to the authors' own pattern bugs, and a metadata scheme anti-correlated with precision) are reported without selection. A previously circulated result has been withdrawn (Section~\ref{sec:rq4}) and a previously published recall figure corrected upward after an error was found in the authors' own matching code
(Section~\ref{sec:scorer}).

\section{\ch{Open Science}}\label{sec:openscience}
\ch{The ruleset, both scoring
implementations, both advisory datasets including the held-out sample with its
selection record, pre-registered protocol and random seed, and the run artifacts
are released under the MIT licence at
\url{https://github.com/CyShield-Security-R-D/recall-first-ruleset}. The production repositories and their per-finding labels are not released. The 214 vendored rules keep their
upstream permissive licences, listed in the repository's third-party licence inventory. Of the 1{,}856 original rules, 193 were written to close coverage gaps found by comparing the ruleset with the community repository's rules and test fixtures. A line-by-line comparison found no copied rule text. The highest overlap between one of their messages and a message in that repository is 7.8\%, although 30 of them share a distinctive rule name with a rule there. Across all original rules, 7.4\% of pattern lines equal a pattern line in that repository, the level expected from shared API names. Because that repository is distributed under the restricted licence described in the Introduction, these rules are listed individually in the repository's provenance inventory. The superseded scoring implementation is
retained unchanged alongside its replacement so that every figure listed in
Table~\ref{tab:superseded} can be reproduced rather than merely inspected. An
offline reproduction harness vendors the verifier's prompt, parsing and provider
code and compares them byte for byte with the deployed platform; at the time of writing the comparison reports 6 differences in the prompt (Section~\ref{sec:threats}).}

\ch{The replication package records the pinned version of every tool, engine,
ruleset and dataset used in each study, so that any reported figure can be
traced to the configuration that produced it.}

\section{Limitations and Future Work}\label{sec:future}
\ch{This section identifies what would strengthen the held-out result now that it exists, beginning with human verification of its labels.}

\ch{A single task dominates the others. The held-out measurement now exists, and its
weakest component is the provenance of its labels. A human expert should
adjudicate a stratified random subset of the 252 cases, together with all 37
cases on which the 2 labelling passes disagreed, and the agreement with the
model labels should be reported. Fifty cases would bound the eligibility and site labels to within roughly 7 percentage points, which is sufficient to
establish whether the rubric is correct as well as repeatable. Until that is
done, the strongest result in this study rests on labels no person has
checked.}

Four further directions for future work are identified.

\begin{enumerate}
    \item \textbf{Independent human annotation of the production dataset.}
    A stratified subsample should be annotated by 2 or more raters
    blind to both the pipeline's verdicts and the adjudicating model's,
    with inter-rater agreement reported as Fleiss' $\kappa$.
    This would provide independent human ground truth for the subsample
    and help establish the reliability of the production results
    reported in Section~\ref{sec:eval}.

    \item \textbf{Re-measurement of the production dataset on the
    shipping ruleset.} The strongest application-code result
    currently describes version 0.2.1, 2 versions behind version 0.4.1.

    \item \textbf{Cross-file reachability.} A caller-side entry-point
    index or interprocedural taint analysis could address the shared
    limitation that Section~\ref{sec:verifier-cve} identifies in both
    the detection and verification stages, which neither a wider
    context window nor better prompting addresses.

    \item \textbf{Integration of control datasets into quality gates.}
    A negative-control dataset should be introduced as a merge gate,
    alongside a positive-control dataset to catch over-narrowing.
    Section~\ref{sec:ablation} shows a previously catalogued failure
    mode reappearing in a rule tier added after the catalogue was
    written, which is what a merge gate rather than a one-off audit
    would have prevented.
\end{enumerate}

Flow-anchored verifier context (supplying the taint source, on-path sanitizer candidates, and the enclosing function in place of the fixed $\pm10$-line window) remains worth testing~\cite{iranmanesh2025zerofalse}. However, it is now expected to help less than the literature suggests,
as the evaluated verifier already receives the dataflow trace alongside
the snippet, and its failures are concentrated where the answer lies
in another file entirely.

It is also noted that the deployed verifier reads attacker-influenced input (source
snippets) and its false\_positive verdict silently suppresses findings.
An adversarial robustness suite (misleading comments, sanitizer-named functions that do not sanitize, poisoned organisation memories) is a prerequisite for
deploying LLM verification in an adversarial setting, and none of the systems
surveyed in Section~\ref{sec:related} demonstrates one.
\ch{Several analyses that would tighten these results need only the stored scans and were not run for this version: a stricter discrimination criterion that requires every detecting rule to fall silent, sensitivity to the matching window, a chance baseline that places findings on random lines of the same file, a paired test of the ruleset without its audit tier against the baseline on the held-out sample, a community baseline paired with Checkov on the production dataset, and scan-time, timeout and verifier-cost figures. Human review of a representative sample of held-out labels, the 2 pre-registered tiers that were not run (Section~\ref{sec:threats}), a re-run of every study on 1 frozen ruleset and 1 scorer checked against a hand-scored sample, a measure of how often developers act on findings, a verifier given more context, and comparisons with CodeQL and agentic LLM scanners require new work and are left for a later version.}

\section{Conclusion}\label{sec:conclusion}
\ch{This study tested a simple idea. Security rules are written to catch as many real vulnerabilities as possible, and a language model then filters out the false alarms. Both stages were tested on production code owned by the authors' organisation, on 319 public vulnerabilities with known fixes, and on 252 further vulnerabilities collected only after the rules were frozen.}

\ch{The main result is that the rules find more real vulnerabilities. On production code, the recall-first ruleset found 18 of the 20 confirmed application-code issues, against 6 for the community baseline. On the 319 public vulnerabilities it found about 1.7 times as many. On the 252 vulnerabilities it had never seen, it found 75, against 42 for the community baseline and 22 for a commercial vendor's rules, with similar precision at the vulnerable site. No ruleset of this kind catches everything. Even the best configuration found about 1 in 3 of the vulnerabilities it could detect in principle, and about half of the real vulnerabilities sampled were out of reach for tools that analyse 1 file at a time.}

\ch{Filtering false alarms proved harder. On production code, the language-model filter removed 96\% of false alarms while keeping 92.5\% of real issues. On public vulnerabilities, however, it also removed real detections, and none of the models tested improved the overall balance between real findings and false alarms, measured as $F_1$. Both stages share the same main limit. Neither can follow data from one file into another, so a filter that sees only a short window of code often cannot confirm that a vulnerability is real.}

\ch{Most false alarms came from fixable bugs in individual rules, not from the recall-first design. Fixing them cut alerts on production code by 93\% while still finding the same confirmed issues, although it brought no measurable gain on new data. The ruleset's own tests had missed these bugs, because they checked that each rule fires on its own example but not that it stays quiet on unrelated code.}

\ch{For security teams, the practical message has 3 parts. A recall-first ruleset finds substantially more real vulnerabilities than the community baseline it was compared with. A language-model filter makes the output manageable, but what it discards must be checked before it is trusted. Finally, rulesets need tests on unrelated code, not only on their own examples. The original rules are released under the MIT licence, so that others can use, test and extend them.}

\section*{Data Availability}
The ruleset in both editions, both scorer versions, the CVE
ground-truth dataset, the held-out sample with its protocol, and the run artifacts are
released under the MIT licence at \url{https://github.com/CyShield-Security-R-D/recall-first-ruleset}. \ch{The production repositories and their per-finding labels are the authors' organisation's code and are not released. The ruleset commits cited below belong to the development history, which is not published. The repository states which of them each released edition matches, and versions 0.2.1, 0.3.0 and 0.4.0 are not included.} Scorer v1 is retained unchanged alongside v2 so that
every superseded figure in Table~\ref{tab:superseded} can be reproduced. An
offline reproduction harness vendors the verifier's prompt, parsing, and provider
code and compares them byte for byte with the live platform, which at the time of writing shows 6 differences in the prompt; its
fidelity gate is a released test suite.

Pinned versions. \emph{Production study}: \texttt{semgrep} 1.173.0,
\texttt{semgrep-rules} at \texttt{40b8c63}, \texttt{checkov} 3.3.11, recall-first ruleset versions 0.2.1 and 0.3.0 (\texttt{6749c1b}). \emph{Verifier census}: recall-first ruleset version 0.4.0
(\texttt{b809f9c}) on \texttt{opengrep} 1.25.0. \emph{CVE study}:
\texttt{opengrep} 1.25.0, \texttt{semgrep} 1.177.0, recall-first ruleset version 0.4.1
(\texttt{3c961c8}), \texttt{semgrep-rules} at \texttt{b26496d}, 401 ground-truth
entries, run 23 Sep 2026. \ch{\emph{Held-out study}: high-sensitivity edition, version 0.4.1 (\texttt{3c961c8}), and low-noise edition, version 0.4.1 low-noise (\texttt{14fd961}), on \texttt{opengrep} 1.25.0; \texttt{semgrep-rules} at \texttt{b26496d} on \texttt{semgrep} 1.173.0; second baseline, GitLab \texttt{sast-rules} at \texttt{83144bd} (17 Nov 2026) on \texttt{semgrep} 1.173.0.} \emph{CVE verifier experiment}: recall-first ruleset version 0.4.0
(\texttt{8971e5b}), scorer v1, \texttt{glm-5.3-flash} 20 Sep 2026 and
\texttt{gpt-6-luna} 21 Oct 2026, system-prompt Secure Hash Algorithm 256 (SHA-256) digest recorded in the artifact.
\ch{\emph{Held-out verifier}: \texttt{glm-5.3-flash}, run 1 on 23 Nov 2026 and runs 2 and 3 on 9 Dec 2026; \texttt{qwen4-35b-a3b} (Alibaba) and \texttt{deepseek-v4.1-flash-1017} (DeepInfra) through OpenRouter, 3 runs each, 9 to 10 Dec 2026.} \ch{\emph{Held-out labels}: \texttt{claude-mythos-5-2} for 823 of the 843 candidates and \texttt{claude-fable-5-2} for 20 RubyGems candidates labelled on 22 Nov 2026, each case labelled twice by the same model under 1 written rubric.}
\emph{Rule inventory}: recall-first ruleset at \texttt{3c961c8}, Semgrep Registry
\texttt{r/all} downloaded 21 Oct 2026 with SHA-256 recorded,
\texttt{semgrep-rules} at \texttt{17e31e1}.

\appendices
\section{Superseded Figures}\label{app:superseded}
Table~\ref{tab:superseded} lists every figure the scorer rebuild replaced, with
its previous value. \ch{All are CVE-dataset figures, and the production study is unaffected. The earlier write-up, scored with v1, described the 319-entry dataset as held out; it is development evidence, and only the sample of Section~\ref{sec:heldout} is held out.} This table is provided so that readers can reconcile earlier figures with
the corrected results and inspect the direction of each change.

\begin{table}[!h]
\caption{Figures superseded by the scorer rebuild (CVE dataset only).}
\label{tab:superseded}
\centering
\small
\begin{tabular}{p{0.28\columnwidth}p{0.28\columnwidth}p{0.28\columnwidth}}
\toprule
Figure & Previous (v1) & Current (v2) \\
\midrule
Discrimination & 21.0 vs.\ 12.5\%, $p = 0.004$ & 22.3 vs.\ 13.2\%, $p \approx 5\!\times\!10^{-6}$ \\
Detection $p$ & 0.00004 & $\approx 6\!\times\!10^{-8}$ \\
Recall-first TP/FN/FP/TN & 121/198/106/213 & 121/182/65/233 \\
Recall-first rec./prec./$F_1$/FPR & 37.9/53.3/44.3/33.2\% & 39.9/65.1/49.5/21.8\% \\
Baseline rec./prec./$F_1$/FPR & 22.9/56.6/32.6/17.6\% & 23.2/66.4/34.4/11.9\% \\
Precision gap, $F_1$ gain & $-3.3$, $+11.7$ pt & $-1.3$, $+15.1$ pt \\
Of 121, fire on the fix too & 75 & 32 persist, 71 discriminated, 17 unresolved, 1 removed \\
Usage-weighted discrim. & 20 vs.\ 12\% & 21.6 vs.\ 12.5\% \\
Dataset status & ``held out, built after all rule work'' & development evidence \\
\bottomrule
\end{tabular}
\end{table}

The dataset was first run at $n = 168$ and expanded to $n = 319$. Every v1 figure
landed within approximately 2 points of its smaller-sample value, and the
ranking was stable across both the expansion and the scorer change. The one
result that did not survive the expansion is the confidence-gate recommendation
withdrawn in Section~\ref{sec:rq4}. A fifth model, \texttt{qwen3.8-27b}, was run once on both advisory datasets before the 3-run design was adopted. It lowered $F_1$ for every ruleset, as the reported models did, and is not reported in the main text because it was not repeated.

\bibliographystyle{IEEEtran}
\bibliography{references_v5}

\end{document}